\documentclass[letterpaper,twocolumn,10pt]{article}

\PassOptionsToPackage{table,dvipsnames}{xcolor}
\usepackage{usenix}

\usepackage{amsmath,amssymb,amsthm}   
\usepackage{bm}

\usepackage{array}
\usepackage{booktabs}
\usepackage{multirow}
\usepackage{makecell}
\usepackage{tabularx}
\usepackage{supertabular}
\usepackage{adjustbox}
\usepackage{threeparttable}

\usepackage{graphicx}
\usepackage{tikz}
\usepackage[skip=10pt]{caption}
\usepackage{subcaption}
\usepackage{tcolorbox}
\tcbuselibrary{skins}

\usepackage[ruled,linesnumbered,vlined]{algorithm2e}
\SetKw{KwAnd}{and}
\usepackage{xspace}
\usepackage{pifont}     
\usepackage{etoolbox}   

\usepackage{microtype}
\makeatletter
\renewcommand\paragraph{%
  \@startsection{paragraph}{4}{\z@}%
  {1.15ex plus .2ex minus .2ex}%
  {-0.3em}%
  {\normalfont\normalsize\bfseries}}
\makeatother

\usepackage{cleveref}
\usepackage{enumitem}

\newlist{rqlist}{itemize}{1}
\setlist[rqlist]{
    label=\textbullet,
    labelindent=0pt,
    leftmargin=*,
    topsep=4pt,
    itemsep=0pt,
    parsep=0pt,
    partopsep=0pt
}   

\definecolor{sectionbg}{gray}{0.92}
\definecolor{readableyellow}{rgb}{0.8, 0.6, 0.0}
\definecolor{readablegreen}{rgb}{0.0, 0.6, 0.0}
\definecolor{lightyellow}{RGB}{255,245,200}
\definecolor{lightred}{RGB}{255,220,220}
\definecolor{lightblue}{RGB}{220,235,255}

\newcommand{\method}{\textsc{Tether}\xspace}

\newcommand{\eg}{\textit{e.g.}\xspace}
\newcommand{\ie}{\textit{i.e.}\xspace}

\newcolumntype{P}[1]{>{\centering\arraybackslash}p{#1}}   

\newtcolorbox{promptbox}[1][]{
  colback=gray!5,
  colframe=gray!60,
  fonttitle=\bfseries\small,
  title=#1,
  boxrule=0.5pt,
  left=6pt,
  right=6pt,
  top=4pt,
  bottom=4pt,
  fontupper=\small
}

\newtcolorbox{takeawaybox}[1]{
  enhanced,
  colback=gray!12,
  colframe=gray!12,
  boxrule=0pt,
  borderline west={4pt}{0pt}{gray!55},
  underlay={
  \shade[top color=black!18, bottom color=white]
    ([yshift=-3.pt]frame.south west)
    rectangle (frame.south east);
},
  sharp corners,
  boxsep=3pt,
  left=7pt,
  right=5pt,
  top=4pt,
  bottom=4pt,
}

\newcounter{ph}
\newcommand{\padthree}[1]{\ifnum#1<100 0\fi\ifnum#1<10 0\fi\number#1}

\definecolor{cleanbg}{HTML}{F2F2F2}
\definecolor{oursbg}{HTML}{E5F2EF}

\begin{document}

\date{}

\title{\Large \bf \method: Robust Watermarking for Diffusion Models \\via Latent Synchronization and Content Binding}

\author{
{\rm Cheng-Yi\ Lee}\\
Michigan State University
\and
{\rm Xiaoqun Liu}\\
Michigan State University
\and
{\rm Zi-Yuan Liu}\\
National Central University
\and
{\rm Vishal Asnani}\\
Adobe Research
\and
{\rm Qiben Yan}\\
Michigan State University
} 


\maketitle

\begin{abstract}
In-generation watermarking has emerged as a promising approach to verifying the provenance of images generated by Latent Diffusion Models (LDMs). However, existing schemes remain vulnerable to removal and forgery attacks, which can cause verifiers to reject legitimately watermarked images and accept forged ones, respectively. In this paper, we uncover a key limitation of removal attacks that induce spatial misalignment: such attacks often evade detection without erasing the watermark, as correcting the resulting offsets largely restores detection. Building on this insight, we present \method, a watermarking framework that combines blind latent synchronization with content binding to resist watermark removal and forgery. First, we embed a predefined synchronization template to guide blind alignment of recovered latents. Second, we derive content-dependent carriers through a keyed projection of semantic features and inject them during the final denoising steps. The verifier then extracts the watermark from the aligned latent and checks its consistency with the received image's semantics. Through extensive evaluations alongside representative watermarking schemes, we show that \method achieves an average true positive rate of $90.8\%$ across eleven removal attacks and an average false acceptance rate of $1.2\%$ across four forgery attacks. We further extend \method to post-hoc watermarking and use its components to harden existing initial-noise schemes against both threats.

\end{abstract}
\section{Introduction}
\label{sec:intro}
Advances in text-to-image (T2I) generative models have lowered the barriers to visual content creation, enabling users to produce photorealistic and semantically rich images. However, these powerful capabilities also raise concerns about misinformation~\cite{jaidka2025misinformation}, evidence forgery~\cite{westerlund2019emergence}, and copyright infringement~\cite{karamolegkou2023copyright}. In response, regulatory initiatives increasingly emphasize the detectability and traceability of AI-generated content~\cite{usbiden2024,uscalaw2024,eupolicy2024}. Digital watermarking~\cite{cox2008digital} has emerged as a promising approach to meet these requirements, supporting provenance verification and copyright attribution of AI-generated imagery~\cite{lee2026proof}. As a proactive defense, service providers (SPs) can inject imperceptible signals into their outputs to support reliable detection and source attribution. Prominent real-world deployments include Google's SynthID~\cite{gowal2025synthid} and Amazon's watermarking system for Titan Image Generator~\cite{aws2024watermark}.

Existing watermarking techniques~\cite{zhao2025sok} can be broadly categorized into post-hoc, fine-tuning-based, and in-generation approaches. Post-hoc methods~\cite{cox2008digital,bui2023rosteals,sander2025watermark} embed watermarks into images after generation, in either the spatial~\cite{li2009generalization} or frequency domain~\cite{al2007combined}, but often face a trade-off between visual fidelity and watermark robustness. Fine-tuning-based methods~\cite{Fernandez2023} instead modify model parameters to condition watermark presence in generated outputs, incurring additional training costs. To address these limitations, recent studies have focused on in-generation watermarking~\cite{wen2023tree, yang2024gaussian, gunn2025an}, which encodes watermark signals directly into the sampling trajectory (\eg, via the initial noise or intermediate denoising steps). By operating on latent representations, this paradigm facilitates integration into existing diffusion models and improves robustness to common image distortions.


\begin{figure}[t]
\centering
    \includegraphics[width=\columnwidth]{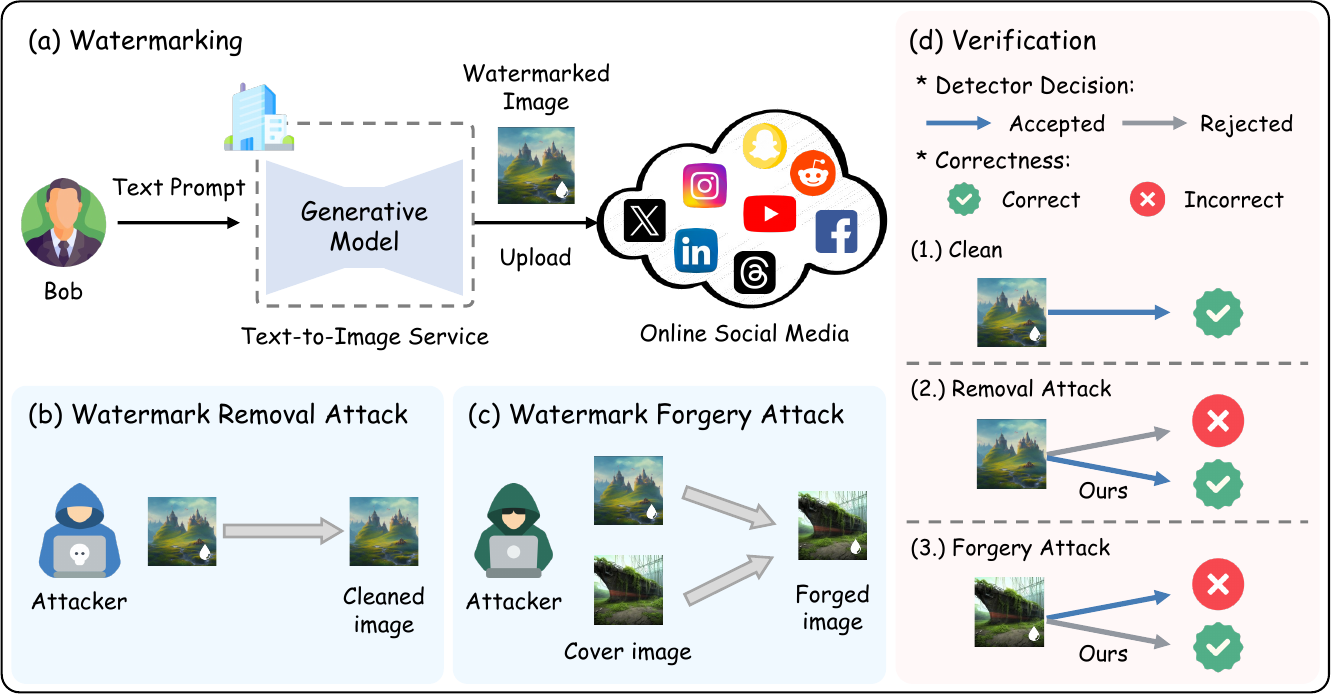}
    \caption{Overview of watermarking and verification for AI-generated images. An adversary may remove watermarks to evade detection or forge them to cause false attribution.}
    \label{fig:overview}
\end{figure}

Despite these advantages, even state-of-the-art (SOTA) in-generation watermarking schemes remain vulnerable to sophisticated attacks that cause SPs to reject legitimately watermarked images (removal) or accept images they have never watermarked (forgery). Notably, most existing attacks leverage publicly available proxy diffusion models to invert a watermarked image into the latent space, making the recovered latent a common attack surface for removal and forgery. The central challenge of generative image watermarking lies in reconciling removal robustness with forgery resistance, \ie, the ability to tolerate semantics-preserving distortions while rejecting forged content. Although prior efforts have sought to achieve both properties, their security assessments largely focus on a limited set of attacks, leaving it unclear whether such protection holds against diverse adversarial strategies.


To address this gap, we systematically evaluate SOTA watermarking schemes against eleven removal and four forgery attacks. Our analysis reveals two key findings. \ding{182}~\textbf{Sensitivity to Latent Misalignment.} Reliable watermark extraction hinges on spatial alignment between the inverted latent and the embedded pattern; minor shifts can substantially degrade detection performance. For example, RAVEN~\cite{shamshad2026raven} employs novel view synthesis to introduce viewpoint changes, suppressing watermark detectability with minimal impact on image semantics. However, we observe that detection largely recovers after realigning the inverted latent (\S\ref{sec:4.1}), indicating that the embedded signal is not entirely erased. \ding{183}~\textbf{Inconsistent Protection Across Threats.} Content-independent schemes (\eg, TR~\cite{wen2023tree} and GS~\cite{yang2024gaussian}) withstand common distortions and some regeneration-based attacks, but latent-level removal attacks (\eg, MarkNull) can disrupt watermark detection. Forgery exposes a separate weakness: because these schemes verify watermarks independently of image semantics, the same watermark can be accepted on images with different content. While content-binding schemes such as SemBind~\cite{zhang2026sembind} enhance forgery resistance, they remain susceptible to certain removal attacks (Table~\ref{tab:comparison_approaches}). More broadly, each of the fourteen existing schemes we evaluate detects fewer than half of the watermarked images under at least one removal attack (\S\ref{sec:rq1}).

Motivated by these findings, we propose \method, an in-generation watermarking scheme built on three key ideas: \ding{182} We design a synchronization template embedded alongside the watermark, enabling the verifier to estimate and correct spatial misalignment in the inverted latent without a reference latent. This facilitates reliable extraction under removal attacks that disrupt spatial correspondence (\eg, RAVEN). \ding{183} We derive a content-dependent carrier from semantic information extracted during denoising and inject it over the remaining steps. The resulting watermark serves as a content-specific identifier, reducing false acceptance of forged images. \ding{184} We further incorporate keyed projection and phase confirmation to assess carrier consistency with image semantics and validate alignment, respectively. Through synchronization and content binding, \method achieves robust watermark detection while resisting forgery. In summary, this work makes the following contributions:

\begin{itemize}
    \item We demonstrate that existing in-generation watermarking schemes are highly sensitive to geometric misalignment in the latents recovered during inversion. Reference-based alignment substantially increases the average true positive rate (TPR) across these schemes, indicating that the underlying watermark signals largely persist.
    
    \item We propose \method, which combines a predefined synchronization template with late-stage embedding of content-dependent carriers. \method derives these carriers by applying a keyed projection to features from a frozen semantic encoder, without additional training.
  
    \item We evaluate \method against eleven removal attacks and four forgery attacks. Compared with fourteen representative watermarking schemes, \method achieves the highest average TPR under removal ($90.8\%$) and average forgery acceptance rate ($1.2\%$).

    \item We extend \method to post-hoc watermarking of existing images and show that integrating its components into existing initial-noise watermarking schemes improves their robustness.
\end{itemize}

\definecolor{goodgreen}{HTML}{168E79}
\definecolor{badred}{HTML}{CC3541}

\newcommand{\gdot}{%
  \tikz[baseline=-0.5ex]\fill[goodgreen] (0,0) circle (0.075cm);}
\newcommand{\rdot}{%
  \tikz[baseline=-0.5ex]\fill[badred] (0,0) circle (0.075cm);}

\newcommand{\rating}[1]{%
  \foreach \i in {1,...,4}{%
    \ifnum\i>#1\rdot\else\gdot\fi%
    \hspace{0.5pt}%
  }%
}

\begin{table}[t]
\centering
\caption{Comparison of content-dependent watermarking schemes across three dimensions: (i) \textbf{Removal Resistance}, the ability to preserve watermark detectability under removal attacks; (ii) \textbf{Forgery Resistance}, the ability to prevent unauthorized watermark attribution; and (iii) \textbf{Efficiency}, the cost of task-specific training and per-image processing.}
\label{tab:comparison_approaches}

\resizebox{\linewidth}{!}{
\begin{tabular}{l*{3}{c}}
\toprule 

\multirow{1}{*}{\textbf{Approach}} & 
\multirow{1}{*}{\textbf{Removal / Resist.}} & 
\multicolumn{1}{c}{\textbf{Forgery / Resist.}} & 
\multirow{1}{*}{\textbf{Efficiency}} \\
\midrule
$\text{SemBind}$~\cite{zhang2026sembind}        & \rating{0} & \rating{3} & \rating{3} \\ 
$\text{SEAL}$~\cite{arabi2025seal}        & \rating{0} & \rating{4} & \rating{2} \\ 
$\text{ISTS}$~\cite{Zhu_2026_CVPR}        & \rating{2} & \rating{3} & \rating{2} \\ 
\midrule
\rowcolor{gray!15}\method (\textbf{Ours}) & \rating{4} & \rating{4} & \rating{4} \\
\bottomrule
\end{tabular}
}
\begin{tablenotes}
\item[] \hspace{2.5em} \footnotesize \rating{4} High \hspace{2.5em} \rating{2} Moderate \hspace{2.5em} \rating{0} Low
\end{tablenotes}
\end{table}

\section{Background}
\label{sec2:background}

\subsection{Latent Diffusion Models}
We formulate \method within the framework of latent diffusion models (LDMs)~\cite{rombach2022high}. Specifically, an LDM consists of two main components: (i) a denoising backbone $\mathcal{U}_{\theta}$ that predicts noise along the latent denoising trajectory, and (ii) a variational autoencoder (VAE) with an encoder $\mathcal{E}$ and a decoder $\mathcal{D}$ that map between images and latents. Image generation begins with an initial noise sample $z_T$ drawn from a standard Gaussian distribution. This latent is progressively denoised into a clean latent $z_0$ using a sampling algorithm (\eg, DDIM~\cite{song2020denoising} or DPM-Solver++~\cite{lu2022dpm}) and subsequently decoded into image space:
\begin{equation*}
x = \mathcal{D}\bigl( \operatorname{Sample}_{T\rightarrow 0}(z_T; \mathcal{U}_{\theta}, u) \bigr), \quad z_T \sim \mathcal{N}(0,\mathbf{I}),
\end{equation*}
where $u$ denotes the conditioning information (\eg, a text prompt). For brevity, we denote this entire generation pipeline by $\Theta(z_T, u)$.

At each denoising step $t$, the backbone $\mathcal{U}_{\theta}$ predicts the noise component of the current latent $z_t$. Under the noise-prediction parameterization~\cite{ho2020denoising}, the corresponding clean latent is estimated as
\begin{equation*}
z_{0\mid t} =
\frac{z_t-\sqrt{1-\bar{\alpha}_t}\,
\mathcal{U}_{\theta}(z_t,t,u)}
{\sqrt{\bar{\alpha}_t}},
\end{equation*}
where $\bar{\alpha}_t$ denotes the cumulative noise schedule at timestep $t$. Diffusion inversion~\cite{song2020denoising, mokady2023null} approximately reverses the generation process to recover the initial noise associated with an input image. Starting from the encoded latent $z_0=\mathcal{E}(x)$, the inversion procedure estimates the initial noise as
$\hat{z}_T =
\operatorname{Inv}_{0\rightarrow T}
(z_0;\mathcal{U}_{\theta},u)$,
where $\hat{z}_T$ denotes the recovered initial noise, which may differ from the original $z_T$ due to inversion errors or modifications to the input image.

\subsection{Formulation of Image Watermarking}
\textbf{Post-hoc} and \textbf{fine-tuning-based watermarking} introduce watermark-dependent modifications to the original cover image $x$ through distinct embedding processes, yielding a watermarked image $x^{(w)} = \Theta(z_T, u) + \delta$, where $\delta$ denotes the watermark-induced residual (or signal). For post-hoc methods, $\delta$ is explicitly produced by the embedding function; for fine-tuning-based methods, $\delta$ corresponds to the implicit change in model outputs resulting from parameter updates, \ie, $\Theta^{(w)}(z_T, u)-\Theta(z_T, u)$.

\textbf{In-generation watermarking} incorporates a predefined pattern into the initial noise or intermediate latents during generation without altering the model parameters, allowing the watermark signal to propagate through the denoising process into the final image. For initial-noise-based watermarking, the watermarked image is generated as $x_w = \Theta(z_T^{(w)}, u)$, where $z_T^{(w)}$ is an approximately Gaussian initial noise constructed by encoding a predefined watermark pattern.

Regardless of the embedding mechanism, watermark detection can be described within a unified framework. Specifically, we define a detector $f:\mathcal{X}\rightarrow\mathbb{R}$ that combines watermark extraction and verification to produce a scalar score for a given image. This score is then compared against a threshold $\tau$ to determine whether the watermark is present.

\subsection{Watermark Removal and Forgery}
Removal attacks perturb watermark signals to bypass watermark detection without substantially sacrificing image quality. Early attacks primarily relied on image distortions~\cite{Fernandez2023,an2024waves} (\eg, JPEG compression, photometric and geometric transformations), but their effectiveness was often limited. In contrast, recent attacks employ more sophisticated strategies based on image regeneration or adversarial optimization. Regeneration-based attacks~\cite{zhao2024invisible, liu2025image} reconstruct watermarked images using generative models to suppress signals. For example, Regen~\cite{zhao2024invisible} computes $x^{(r)} = \mathcal{R}\bigl(\mathcal{E}(x^{(w)})+\epsilon\bigr)$ with $\epsilon\sim\mathcal{N}(0,\sigma^2\mathbf{I})$, where $\mathcal{E}$ embeds the image into a latent space and $\mathcal{R}$ is a generative reconstruction operator. Adversarial attacks~\cite{kassis2025unmarker,cao2026marknull} optimize perturbations to mislead the watermark detector under perceptual constraints. MarkNull~\cite{cao2026marknull}, for instance, minimizes noise–latent alignment to disrupt watermarks through on-manifold latent manipulation.

Forgery attacks~\cite{muller2025black, zhu2025optimization}, by contrast, manipulate non-watermarked images so that they are falsely detected as watermarked, resulting in content misattribution. Imprint~\cite{muller2025black} leverages a proxy diffusion model $\Theta_{\mathcal{A}}$ to estimate the initial noise of a watermarked image via inversion, \ie, $\tilde{z}_T^{(w)} = \operatorname{Inv}_{\mathcal{A}}(x^{(w)}; u_{\mathcal{A}})$, where $u_{\mathcal{A}}$ denotes the adversary's conditioning information. The estimated latent $\tilde{z}_T^{(w)}$ then supports two strategies. Guidance-based methods regenerate images from $\tilde{z}_T^{(w)}$ under new textual or structural conditions (\eg, reprompting and ControlNet-guided editing), whereas optimization-based methods seek a perturbation $\Delta$ to the proxy-inverted cover latent $\tilde{z}_T^{(c)}$ such that $\tilde{z}_T^{(c)}+\Delta$ approximates $\tilde{z}_T^{(w)}$.
\section{Problem Formulation}

\subsection{System Model}
We consider three entities: a service provider (SP), users, and an adversary $\mathcal{A}$. The SP operates a text-to-image (T2I) generation service based on a latent diffusion model and holds a secret key $k$ for watermarking. Upon receiving a user prompt, the SP generates a watermarked image using $k$ and returns it to the user. The generated images may subsequently be shared on public platforms or undergo benign transformations, such as compression and resizing. The adversary can obtain these images directly from the service or through publicly available sources. During verification, the SP uses $k$ to examine a received image $x'$ for a valid watermark. This process does not require access to the original image, generation prompt, or initial noise. We assume that the SP is trusted and that $k$ remains secret from the adversary.


\subsection{Threat Model}
\label{sec:threat}
\noindent\textbf{Adversary's Goals.}
We consider two adversarial scenarios: (1)~\emph{watermark removal} and (2)~\emph{watermark forgery}. Let $f(\cdot)$ denote the watermark verification score computed by the SP using its secret key, where a higher score indicates stronger watermark evidence, and let $\tau$ denote the corresponding decision threshold. We formalize the objectives of these attacks as follows.

\noindent\textit{Removal Attacks.}
Given a watermarked image $x^{(w)}$ generated by the SP, the adversary aims to produce an attacked image $x^{(r)}$ that satisfies two conditions:


(i) Watermark Evasion: The verification score of $x^{(r)}$ must fall below the decision threshold:
\begin{equation*}
f(x^{(r)}) < \tau.
\end{equation*}

(ii) Visual Stealthiness: The attacked image $x^{(r)}$ must remain perceptually similar to $x^{(w)}$:
\begin{equation*}
\operatorname{dist}_{\mathrm{img}}(x^{(r)}, x^{(w)}) \le \epsilon_r,
\end{equation*}
where $\operatorname{dist}_{\mathrm{img}}$ denotes a perceptual distance metric (\eg, LPIPS), and $\epsilon_r$ specifies the maximum allowable distortion.

\noindent\textit{Forgery Attacks.}
Given watermarked images obtained from the service, the adversary aims to generate a forged image $x^{(f)}$ that satisfies two conditions:



(i) False Acceptance: The verification score of $x^{(f)}$ must meet or exceed the decision threshold:
\begin{equation*}
f(x^{(f)}) \ge \tau.
\end{equation*}

(ii) Semantic Fidelity: The forged image $x^{(f)}$ must align with the target content $\mathcal{C}$ specified by the adversary (\eg, a text prompt or a cover image):
\begin{equation*}
\operatorname{dist}_{\mathrm{sem}}(x^{(f)}, \mathcal{C}) \le \epsilon_f,
\end{equation*}
where $\operatorname{dist}_{\mathrm{sem}}$ measures the semantic discrepancy between $x^{(f)}$ and $\mathcal{C}$, and $\epsilon_f$ denotes the corresponding tolerance.



\noindent \textbf{Adversary's Knowledge.} We consider an adversary who knows that the target T2I generation service is built upon an LDM. In the baseline setting, the adversary has no prior knowledge of the deployed watermarking scheme's embedding, extraction, or verification procedures. In the adaptive setting (\S\ref{sec:rq3}), the adversary is granted partial knowledge of the watermarking scheme, such as the key-independent synchronization template for removal and parts of the semantic feature pipeline for forgery.



\noindent\textbf{Adversary's Capabilities.} We assume that the black-box adversary can submit arbitrary prompts to $\Theta$ to obtain watermarked images. The adversary lacks access to prompts submitted by legitimate users and to paired samples (\ie, watermarked and non-watermarked images generated from the same prompt). The adversary also has white-box access to an open-source proxy model $\Theta_{\mathcal{A}}$, which may share $\Theta$'s backbone or be a different model from a similar generative domain. We specify the adversary's access to the verifier for each adaptive attack in Section~\ref{sec:rq3}. In these evaluations, the adversary selects candidate images without verifier feedback. We then use the verifier to measure attack success on the selected images.

\section{Motivation}
\label{sec:4}

\subsection{Does Detection Failure Imply Removal?}
\label{sec:4.1}
Prior studies~\cite{fang2025syntag, yeh2026intrinsic} have shown that geometric distortions can disrupt the spatial alignment of watermark signals and introduce errors during diffusion inversion, preventing existing detectors from reliably extracting watermarks. To address this issue, SynTag~\cite{fang2025syntag} fine-tunes a VAE decoder to embed synchronization features and uses a prediction network to correct distorted images before watermark extraction. Meanwhile, recent removal attacks, such as NFPA~\cite{qiufuture} and RAVEN~\cite{shamshad2026raven}, exploit latent-space transformations (\eg, optical-flow-based warping and viewpoint modulation) to evade watermark detection while preserving image fidelity. However, successful evasion does not necessarily imply watermark removal, and the process itself may introduce detectable forensic traces~\cite{goonatilake2026removing}. It remains unclear whether these attacks eliminate the watermark signal or merely cause the detector to fail.

\begin{figure}[t]
    \centering
    \includegraphics[width=0.85\linewidth]{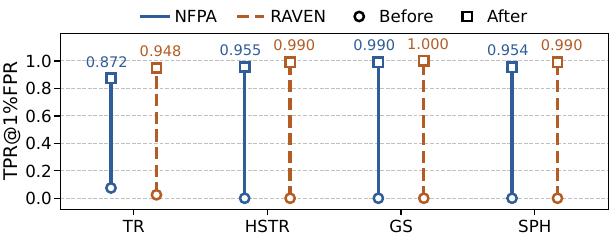}
    \caption{Detection rates of existing watermarks before and after latent alignment under NFPA and RAVEN attacks.}
    \label{fig:removal-sync}
\end{figure}

To answer this question, we develop a reference-assisted latent alignment procedure that corrects the spatial displacement between $\hat{z}_T$ and the initial noise $z_T$, which is accessible to the SP. Specifically, we estimate the spatial shift as
\begin{equation}
    d^{*} = \operatorname*{arg\,max}_{d\in\mathbb{Z}^2,\ \|d\|_\infty\le D} \operatorname{NCC}\bigl(\mathcal{T}_{d}(\hat{z}_T), z_T\bigr),
\end{equation}
where $D$ bounds the per-axis search range, $\mathcal{T}_{\mathbf{d}}$ denotes a non-circular, zero-padded translation, and $\operatorname{NCC}(\cdot,\cdot)$ computes the normalized cross-correlation over the valid overlapping region for each shift. We then apply the original watermark detector to the aligned latent $\mathcal{T}_{d^*}(\hat{z}_T)$. We consider four watermarking schemes (TR~\cite{wen2023tree}, HSTR~\cite{lee2025semantic}, GS~\cite{yang2024gaussian}, and SPH~\cite{hu2026spherical}) under two removal attacks (NFPA~\cite{qiufuture} and RAVEN~\cite{shamshad2026raven}). Figure~\ref{fig:removal-sync} compares the detection rates before and after latent alignment. Before alignment, NFPA and RAVEN reduce the true positive rate (TPR) to at most $7.5\%$ across all four schemes. After alignment, the TPR increases to $87.2\%$--$100.0\%$ under both attacks (\eg, from $2.5\%$ to $94.8\%$ for TR under RAVEN). 

\begin{takeawaybox}{}
\textbf{Observation.} Watermark detection failure does not necessarily imply watermark removal. For removal attacks that induce spatial misalignment, latent alignment can restore the detectability of residual watermark signals.
\end{takeawaybox}

\subsection{From Recovery to Reliable Detection} \label{sec:4.2}
The findings in Section~\ref{sec:4.1} raise a further question: \emph{how can watermarking schemes support reliable synchronization and detection under geometric distortions?} Although Figure~\ref{fig:removal-sync} shows that watermark detection can be restored under certain removal attacks, the procedure depends on the per-image initial noise $z_T$ as a reference to estimate spatial displacement, making it impractical for blind verification. This motivates the use of an explicit synchronization template that serves as a dedicated geometric reference, separate from the watermark carrier used for verification. However, such a content-independent template facilitates geometric alignment without establishing watermark authenticity. An adversary can transfer it along with the watermark signal to images with altered content, so synchronization alone cannot prevent forgery.

Forgery remains a challenge even for schemes that withstand common image distortions. For example, GS has an average forgery acceptance rate of $94.2\%$ across the four attacks evaluated in Section~\ref{sec:rq2}. Content-dependent schemes address this risk by binding watermarks to image semantics so that the verifier can check whether the extracted signal matches the received image's content. ISTS~\cite{Zhu_2026_CVPR} uses semantic features to select the embedding timestep and location, while SemBind~\cite{zhang2026sembind} derives semantic masks from a learned hashing network. In our removal evaluation (\S\ref{sec:rq1}), however, SemBind fails to detect watermarks under NFPA and RAVEN, and ISTS degrades substantially under Rinse and MarkNull. Both schemes rely on task-specific trained components.



\begin{takeawaybox}{}
\textbf{Design Requirements.} Embedding should bind the
watermark carrier to image content, and verification should first align the recovered latent without a reference and then check carrier--content consistency. Neither stage should require task-specific model training.
\end{takeawaybox}

\section{Methodology} 
\label{sec:5}

\begin{figure*}[t]
\centering
\includegraphics[width=\linewidth]{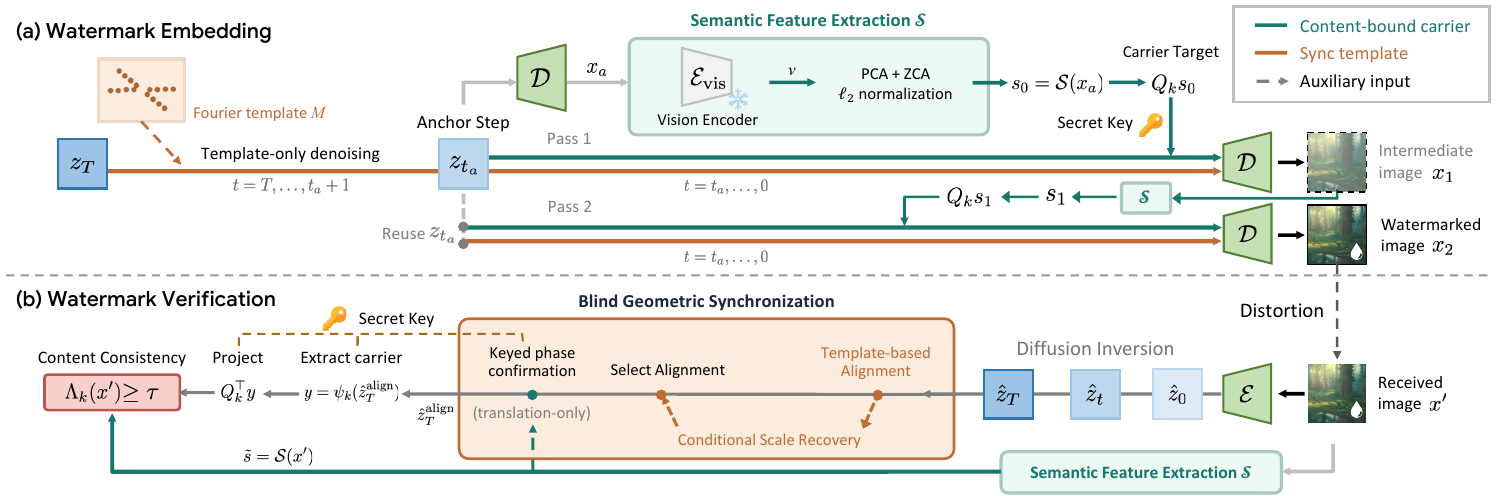}
\caption{Overview of the proposed watermarking pipeline.}
\label{fig:tether_overview}
\end{figure*}

\subsection{Overview}
Figure~\ref{fig:tether_overview} illustrates \method, a zero-bit in-generation watermarking framework that combines blind spatial synchronization with content binding. During embedding, the SP injects a Fourier-domain synchronization template along the denoising trajectory to facilitate spatial alignment. The watermark signal is derived from semantic features obtained at a later denoising step and encoded into Fourier carriers through a key-dependent transformation, thereby binding the watermark to the generated content. During verification, the verifier uses the synchronization template to estimate geometric offsets and correct the recovered latent accordingly, followed by keyed phase confirmation to reject spurious corrections. It then assesses the consistency between the extracted watermark signal and the semantic features of the received image.


\subsection{Watermark Embedding}
\noindent\textbf{Synchronization Template Generation.} As shown in Section~\ref{sec:6}, geometric distortions (\eg, translation and scaling) misalign the extracted watermark signal with the expected carriers, severely degrading detection. To enable alignment, we construct an X-shaped binary mask $\mathbf{M}\in\{0,1\}^{h\times w}$ as a synchronization template on the centered 2-D Fourier spectrum of the latent, where $h$ and $w$ denote its spatial dimensions. The nonzero entries of $\mathbf{M}$ are placed along two rays originating from the zero-frequency (DC) component at angles $\gamma_1$ and $\gamma_2$. Each ray contains $K$ entries at radii $\lfloor\rho_i h/2\rfloor$, where $\rho_i\in(0,1)$ for $i=1,\ldots,K$. To preserve Hermitian symmetry, we also include the negative-frequency counterpart of each entry. We denote the resulting synchronization frequency set by $\Omega_{\mathrm{sync}}=\operatorname{supp}(\mathbf{M})$, with $|\Omega_{\mathrm{sync}}|=4K$.

\method injects the synchronization template at every denoising step $t$ to maintain it throughout generation. Specifically, we modify the centered Fourier spectrum $\mathcal{F}(z_{0\mid t})$ of the predicted clean latent $z_{0\mid t}$ at the frequencies in $\Omega_{\mathrm{sync}}$ on channel $c$:
\begin{equation}
    z_{0\mid t}^{+} = \mathcal{F}^{-1}\Big((\mathbf{1} - \mathbf{M}_c) \odot \mathcal{F}(z_{0\mid t}) + \mathbf{M}_c \odot \mathbf{T}_t \Big),
\label{eq:template}
\end{equation}
where $\mathbf{M}_c$ applies $\mathbf{M}$ to the designated channel $c$, and $\mathbf{T}^t$ contains the injected Fourier coefficients. For each selected frequency $\boldsymbol{\nu}$, we assign the template coefficients as
\begin{equation*}
    \mathbf{T}^t[\boldsymbol{\nu}] = \mu^t + \lambda_{\mathrm{sync}}\,\sigma^t,
    \qquad
    \mathbf{T}^t[-\boldsymbol{\nu}] = \overline{\mathbf{T}^t[\boldsymbol{\nu}]}.
\end{equation*}
Here, $\mu^t$ and $\sigma^t$ denote the mean and standard deviation of complex Fourier coefficients over the entire spectrum, respectively, while $\lambda_{\mathrm{sync}}$ controls the trade-off between visual fidelity and synchronization reliability. We process conjugate pairs sequentially, recomputing $\mu_t$ and $\sigma_t$ after each one.

\noindent \textbf{Content-Bound Carrier Construction.} 
Binding watermark signals to image content mitigates forgery (\S\ref{sec:4.2}), yet in-generation watermarks typically embed their signals in the initial noise, before any visual structure has emerged. \method therefore constructs a content-bound carrier from semantic features obtained at a late denoising step, termed the anchor step $t_a$ and chosen to balance semantic consistency with the number of steps remaining for carrier injection (\S\ref{sec:ablation}). To this end, we decode the predicted clean latent $z_{0\mid t_a}$ into an intermediate image $x_a$ and extract its visual embedding $\mathbf{v}$ using a pretrained vision encoder $\mathcal{E}_{\mathrm{vis}}$. We then project $\mathbf{v}$ onto $m$ principal components of the encoder embedding space, excluding the leading $j_0$ components to reduce the influence of category-level features shared across similar images; the selected components form a projection matrix $P \in \mathbb{R}^{d_{\mathrm{vis}} \times m}$. Finally, we center the normalized projected embedding by subtracting $\mu_{\mathrm{pca}} \in \mathbb{R}^m$ and apply a zero-phase component analysis (ZCA) whitening transform $\mathbf{W} \in \mathbb{R}^{m \times m}$ to decorrelate the feature dimensions and equalize their variances. The resulting semantic representation is
\begin{equation}
    s = \operatorname{norm}\Big(
    \mathbf{W}^\top\big(\operatorname{norm}(\mathbf{P}^\top v)-\mu_{\mathrm{pca}}\big)
    \Big) \in \mathbb{S}^{m-1},
    \label{eq:semantic}
\end{equation}
where $\operatorname{norm}(\cdot)$ denotes $\ell_2$ normalization. We denote the complete semantic feature extraction by $\mathcal{S}(\cdot)$, such that $s=\mathcal{S}(x_a)$.

While $\mathbf{s}$ is computed solely from image content, its transformation into a watermark carrier is determined by the secret key $k$. Using $k$, we derive a matrix $\mathbf{Q}_k \in \mathbb{R}^{2N \times m}$ with orthonormal columns, together with a set $\Omega_k$ of $N$ carrier frequencies. We select these frequencies via a key-seeded permutation within a mid-frequency band, taking at most one frequency from each conjugate pair and excluding annular regions around the template radii to avoid interference with $\Omega_{\mathrm{sync}}$. The carrier vector is then given by
    $\mathbf{y}_k^\star(\mathbf{s}) = \mathbf{Q}_k \mathbf{s} \in \mathbb{R}^{2N}$.
Each consecutive pair of entries in $\mathbf{y}_k^\star(\mathbf{s})$ forms a complex coefficient assigned to a frequency in $\Omega_k$. As in the synchronization template, its complex conjugate is placed at the corresponding negative frequency. By construction, $\mathbf{Q}_k^\top \mathbf{y}_k^\star(\mathbf{s}) = \mathbf{s}$, allowing the key holder to recover the semantic representation for verification.



\noindent \textbf{Content-Bound Carrier Injection.}
At each step $t \le t_a$, let $\psi_k(z) \in \mathbb{R}^{2N}$ denote the coefficients of $\mathcal{F}(z)$ on channel $c$ at the frequencies in $\Omega_k$, arranged as in $\mathbf{y}_k^\star(\mathbf{s})$, and let $\mathbf{y}_t = \psi_k(z^{+}_{0\mid t})$. Rather than overwriting these coefficients, \method moves their keyed coordinates $\mathbf{a}_t = \mathbf{Q}_k^\top \mathbf{y}_t$ toward $\kappa_t \mathbf{s}$:
\begin{equation}
    \hat{\mathbf{a}}_t = \mathbf{a}_t + \eta_t(\kappa_t \mathbf{s} - \mathbf{a}_t),
    \qquad
    \eta_t = \min\!\Big(1, \frac{\beta_t}{\|\kappa_t \mathbf{s} - \mathbf{a}_t\|_2}\Big),
    \label{eq:carrier_update}
\end{equation}
where $\kappa_t$ controls the carrier strength and $\beta_t$ bounds the per-step coefficient displacement. The carrier coefficients are then updated to $\mathbf{y}_t + \mathbf{Q}_k(\hat{\mathbf{a}}_t - \mathbf{a}_t)$, and components outside the keyed subspace are mildly attenuated (Appendix~A). 


However, carrier injection can slightly alter the generated image, causing the semantic representation $\mathbf{s}$ extracted at $t_a$ to deviate from that of the final image. Such a discrepancy may compromise the reliability of content-bound verification. Ideally, the representation used for injection should match the semantic representation of the resulting watermarked image, \ie, $\mathbf{s}=\mathcal{S}(x)$. To approximate this fixed point, \method employs a two-pass refinement. The first pass generates $x_1$ using $\mathbf{s}_0=\mathbf{s}$, while the second resumes denoising from the latent at $t_a$ and injects the carrier based on the updated representation $\mathbf{s}_1=\mathcal{S}(x_1)$ to produce the final output.


\subsection{Watermark Extraction and Verification}
Given a received image $x'$, \method first recovers its initial noise $\hat{z}_T$ via diffusion inversion. It then applies blind geometric synchronization to obtain an aligned latent $\hat{z}_T^{\mathrm{align}}$, extracts the carrier $\mathbf{y} = \psi_k(\hat{z}_T^{\mathrm{align}})$, and verifies its consistency with the semantic representation of $x'$ (See Appendix~A for details). 

\noindent \textbf{Blind Geometric Synchronization.} \method estimates translation from the synchronization template, recovers scale when needed, and uses keyed phase confirmation to reject spurious translation corrections. A translation $\mathbf{d}=(d_1,d_2)$ induces a linear phase ramp in the Fourier domain. Using the template's zero phase as the reference, we estimate the displacement by maximizing the phase coherence over the synchronization frequencies $\boldsymbol{\nu}=(\nu_1,\nu_2)\in\Omega_{\mathrm{sync}}$:
\begin{equation}
    \hat{\mathbf{d}} = \operatorname*{arg\,max}_{\|\mathbf{d}\|_\infty \le D}
    \frac{1}{|\Omega_{\mathrm{sync}}|}\sum_{\boldsymbol{\nu}\in\Omega_{\mathrm{sync}}}
    \cos\!\Big(\phi_{\boldsymbol{\nu}}
    + 2\pi\big(\tfrac{\nu_1 d_1}{h} + \tfrac{\nu_2 d_2}{w}\big)\Big),
    \label{eq:translation_search}
\end{equation}
where $\phi_{\boldsymbol{\nu}}=\angle\mathcal{F}(\hat{z}_T)_c[\boldsymbol{\nu}]$ denotes the observed phase at $\boldsymbol{\nu}$. The template evidence comprises the phase coherence, its gain over the unshifted latent, and the template magnitude. We apply the estimated displacement in the Fourier domain only if all three measures exceed
their respective thresholds.

When the template evidence is insufficient to rule out rescaling, \method infers the scale factor from interpolation traces~\cite{popescu2005exposing}. If we detect rescaling, we restore the image to its inferred original scale, re-invert the image, and repeat the translation search. We retain the restored candidate only if its template evidence meets the same three thresholds and improves upon that of the candidate at the input scale. For translation-only alignment, phase wrapping can weaken carrier consistency even as residual displacement decreases. Therefore, we use keyed phase confirmation to accept a candidate shift only if it sufficiently increases overall phase coherence between $\mathbf{y}$ and the target carrier $\mathbf{y}_k^\star(\mathcal{S}(x'))$ and improves phase agreement at a majority of frequencies in $\Omega_k$. Otherwise, we revert to the uncorrected latent $\hat{z}_T$. For rotation, we estimate the angle from the template rays and follow the same correction and search procedure (\S A.3.)




\noindent\textbf{Content-Bound Verification.} We compute the semantic representation $\tilde{\mathbf{s}}=\mathcal{S}(x')$ of the received image using the same pipeline as in embedding, and measure its consistency with the keyed carrier coordinates $\mathbf{Q}_k^\top\mathbf{y}$ as
\begin{equation}
    \Lambda_k(x') = \frac{\big|\langle \mathbf{Q}_k^\top \mathbf{y},\, \tilde{\mathbf{s}}\rangle\big|}{\|\mathbf{Q}_k^\top \mathbf{y}\|_2},
    \label{eq:score}
\end{equation}
for $\mathbf{Q}_k^\top\mathbf{y}\neq\mathbf{0}$. \method accepts $x'$ as watermarked under $k$ if $\Lambda_k(x') \ge \tau$. Hence, a carrier is accepted only if it matches the content of its host image, which penalizes transplanting it onto images with different semantics. Owing to the projection by $\mathbf{Q}_k^\top$ and subsequent normalization, the score is unaffected by components outside the keyed subspace and invariant to carrier magnitude. A removal attack could evade a one-sided test by reversing the carrier direction rather than erasing it, since an image with strongly negative alignment would be classified as non-watermarked. We therefore take the absolute value, making the test two-sided.

\section{Experiments} 
\label{sec:6}


Our evaluation addresses four research questions.
\begin{rqlist}
    \item \textbf{RQ1 (Removal Robustness).} How robust is \method to removal attacks and common image distortions compared with existing schemes (\S\ref{sec:rq1})?
    \item \textbf{RQ2 (Forgery Resistance).} How resistant is \method to forgery attacks compared with existing schemes (\S\ref{sec:rq2})?
    \item \textbf{RQ3 (Adaptive Security).} How does \method perform under adaptive attacks targeting its synchronization and content binding (\S\ref{sec:rq3})?
    \item \textbf{RQ4 (Fidelity and Generalization).} How well does \method preserve image quality and generalize to flow-matching models (\S\ref{sec:rq4})?
\end{rqlist}

Unless otherwise noted, RQ1 and RQ2 follow the default threat model (\S\ref{sec:threat}), whereas RQ3 considers adaptive adversaries with partial knowledge of \method's design. We also conduct ablation studies to evaluate key design choices (\S\ref{sec:ablation}).




\subsection{Experimental Setup}
\label{sec:expt_setup}
\noindent \textbf{Models and Datasets.} In this work, we use Stable Diffusion 2.1 (SD2.1)~\cite{rombach2022high} as the default backbone for watermarked image generation, with a 50-step DPM-Solver~\cite{lu2022dpm} sampler. For each method, we generate 1,000 samples at a resolution of $512 \times 512$ using prompts chosen from the Stable Diffusion Prompts (SDP) dataset~\cite{santana2022stable}. In addition, we evaluate Imprint-R on a reduced set of 100 watermarked images per method because of their computational cost. We test the forgery attacks Imprint-F and PnP on 100 cover images each from the MS-COCO dataset~\cite{lin2014microsoft}.

\noindent \textbf{Watermarking Baselines.} We compare \method against fourteen representative in-generation watermarking methods: TR~\cite{wen2023tree}, Ring-ID~\cite{ci2024ringid}, Shallow~\cite{lishallow}, HSTR~\cite{lee2025semantic}, HSQR~\cite{lee2025semantic}, GS~\cite{yang2024gaussian}, T2S~\cite{yang2025t2smark}, PRCW~\cite{gunn2025an}, SPH~\cite{hu2026spherical}, TAG-WM~\cite{chen2025tag}, GaussMarker~\cite{li2025gaussmarker}, SemBind~\cite{zhang2026sembind}, SEAL~\cite{arabi2025seal}, and ISTS~\cite{Zhu_2026_CVPR}. The first five methods embed watermarks in the Fourier domain of latents, with Shallow injecting its watermark at an intermediate denoising step. The next five methods encode watermark information into the initial Gaussian noise through different sampling and coding strategies. GaussMarker employs a dual-domain watermarking mechanism, whereas the last three methods incorporate content-dependent watermarking to withstand forgery attacks. 


\noindent \textbf{Attack Baselines.} We evaluate the robustness of \method against SOTA eleven watermark removal attacks and four forgery attacks, covering a broad range of attack mechanisms. The removal attacks are divided into three categories: ($i$) regeneration-based attacks, including Regen~\cite{zhao2024invisible}, CtrlRegen+~\cite{liu2025image}, NFPA~\cite{qiufuture}, RAVEN~\cite{shamshad2026raven}, and Rinse~\cite{an2024waves}; ($ii$) adversarial attacks, including VAE-R~\cite{jain2025forging}, UnMarker~\cite{kassis2025unmarker}, Imprint-R~\cite{muller2025black}, MarkNull, and MarkNull-A~\cite{cao2026marknull}; and ($iii$) the projection-based attack DAWN~\cite{meshram2026lowcompute}. For watermark forgery, we consider four attacks, two based on guided regeneration (PnP~\cite{zhu2025optimization}, Reprompt~\cite{muller2025black}) and two on latent-space optimization (Imprint-F~\cite{muller2025black}, VAE-F~\cite{jain2025forging}). We follow the attack configurations in the original papers (see Appendix~B.2).



\newcommand{\rot}[1]{%
  \makebox[0pt][l]{\hspace{-0.7em}\rotatebox{60}{\small #1}}}

\begin{table*}[t]
\centering
\small
\setlength{\tabcolsep}{6.2pt}
\renewcommand{\arraystretch}{1.1}
\caption{Detection rates of watermarking methods under removal attacks, reported as TPR at a common FPR of $1\%$. Higher values indicate greater robustness. The last column reports the average TPR across all removal attacks.}
\label{tab:removal}
\begin{tabular}{@{}l
    >{\columncolor{cleanbg}}c
    *{11}{c}
    P{1cm}@{}}
\toprule
\textbf{Methods} & \rot{Clean}
& \rot{Regen}
& \rot{Rinse}
& \rot{CtrlRegen+}
& \rot{DAWN}
& \rot{RAVEN}
& \rot{NFPA}
& \rot{Imprint-R}
& \rot{UnMarker}
& \rot{VAE-R}
& \rot{MarkNull}
& \rot{MarkNull-A}
& \rot{\textbf{Avg.}} \\
\midrule
TR~\cite{wen2023tree}      & 0.945 & 0.950 & 0.985 & 0.781 & 0.317 & 0.025 & 0.075 & 0.020 & 0.035 & 0.879 & 0.142 & 0.881 & 0.463 \\
Ring-ID~\cite{ci2024ringid} & \underline{0.999} & 0.991 & 0.924 & 0.942 & 0.561 & 0.000 & 0.004 & 0.000 & 0.000 & \underline{0.999} & 0.039 & 0.852 & 0.483 \\
Shallow~\cite{lishallow} & 0.916 & 0.511 & 0.152 & 0.000 & 0.063 & 0.000 & 0.000 & 0.000 & 0.000 & 0.271 & 0.000 & 0.000 & 0.090\\ 
HSTR~\cite{lee2025semantic} & 0.997 & 0.930 & 0.543 & 0.085 & 0.248 & 0.000 & 0.000 & 0.000 & 0.000 & 0.927 & 0.006 & 0.031 & 0.252\\
HSQR~\cite{lee2025semantic}  & \textbf{1.000} & \textbf{1.000} & 0.993 & 0.986 & 0.827 & 0.000 & 0.000 & 0.000 & 0.000 & 0.995 & \underline{0.725} & 0.002 & 0.503 \\
GS~\cite{yang2024gaussian}   & \textbf{1.000} & \textbf{1.000} & \textbf{1.000} & \textbf{1.000} & \textbf{0.911} & 0.000 & 0.000 & 0.000 & 0.000 & \underline{1.000} & 0.054 & 0.412 & 0.489 \\ 
T2S~\cite{yang2025t2smark}       & \underline{0.999} & \textbf{1.000} & \textbf{1.000} & \textbf{1.000} & \underline{0.872} & 0.057 & 0.072 & \underline{0.960} & 0.069 & \textbf{1.000} & 0.576 & 0.385 & 0.636\\ 
TAG-WM~\cite{chen2025tag} & \textbf{1.000} & \textbf{1.000} & \textbf{1.000} & \textbf{1.000} & 0.866 & 0.000 & 0.001 & 0.000 & 0.000 & \textbf{1.000} & 0.209 & 0.529 & 0.510\\  
GaussMarker~\cite{li2025gaussmarker}   & \textbf{1.000} & \textbf{1.000} & \underline{0.999} & 0.947 & 0.742 & 0.806 & \underline{0.687} & 0.110 & \textbf{0.952} & \underline{0.999} & 0.248 & \underline{0.970} & \underline{0.769}\\
PRCW~\cite{gunn2025an}  & 0.996 & 0.793 & 0.567 & 0.034 & 0.218 & 0.000 & 0.000 & 0.000 & 0.000 & 0.514 & 0.000 & 0.000 & 0.193\\
SPH~\cite{hu2026spherical}    & \underline{0.999} & 0.978 & 0.983 & 0.541 & 0.607 & 0.000 & 0.000 & 0.610 & 0.000 & 0.969 & 0.009 & 0.000 & 0.427\\ 
SemBind~\cite{zhang2026sembind} & 0.997 & \underline{0.992} & 0.993 & 0.969 & 0.767 & 0.000 & 0.001 & 0.000 & 0.000 & 0.991 & 0.095 & 0.310 & 0.465 \\ 
SEAL~\cite{arabi2025seal} & 0.682 & 0.079 & 0.016 & 0.001 & 0.035 & 0.000 & 0.000 & 0.000 & 0.000 & 0.205 & 0.005 & 0.001 & 0.031\\
ISTS~\cite{Zhu_2026_CVPR} & 0.961 & 0.682 & 0.404 & 0.831 & 0.641 & \underline{0.842} & 0.664 & 0.490 & 0.888 & 0.961 & 0.228 & 0.754 & 0.671 \\
\midrule
\rowcolor{green!7}
\method (\textbf{Ours}) & \textbf{1.000} & \textbf{1.000} & \textbf{1.000} & \underline{0.996} & 0.689 & \textbf{0.850} & \textbf{0.748} & \textbf{1.000} & \underline{0.934} & \textbf{1.000} & \textbf{0.777} & \textbf{0.997} & \textbf{0.908}\\
\bottomrule
\end{tabular}
\end{table*}

\noindent \textbf{Implementation Details.} To construct content-dependent watermark signals, we adopt a frozen DINOv3 ViT-L/16~\cite{simeoni2025dinov3} and reduce its 1,024-dimensional CLS features to 32 dimensions through PCA and ZCA, discarding the leading 16 components. A carrier basis derived from a 256-bit secret key maps this representation onto 128 pairs of conjugate-symmetric Fourier coefficients in the fourth latent channel. During the initial generation pass, \method decodes the predicted latent at the anchor step $t_a$, \ie, the fifth-to-last denoising step, and extracts semantic features from it. We embed the content-dependent signal from $t_a$ onward, while applying the synchronization template at all 50 denoising steps with $\lambda_{\mathrm{sync}}=0.9$. For synchronization, we construct a template with four radial positions along each of two rays ($1^\circ$ and $135^\circ$) and restrict the translation search to $\pm8$ latent cells per axis. Further implementation details are provided in Appendix~A.1. 


\noindent \textbf{Evaluation Metrics.} For watermark detection, we report the true positive rate (TPR) at a common false positive rate of $10^{-2}$ for all evaluated schemes. The corresponding detection thresholds are set according to $p$-values (for TR) and $\ell_1$ distances for frequency-domain schemes, bit accuracy for bitstream-level schemes, and the content-consistency score $\Lambda_k$ for \method. A higher TPR reflects greater robustness against removal attacks, whereas a lower forgery acceptance rate indicates stronger resistance to forgery. To quantify both pixel-level and perceptual fidelity, we compute PSNR, SSIM, and LPIPS~\cite{zhang2018unreasonable}. We also consider generation quality in terms of distributional similarity (FID~\cite{heusel2017gans}) and text-image alignment (CLIP score~\cite{hessel2021clipscore}). Bold (underlined) numbers indicate the best (second-best) results.

\noindent \textbf{Environment.} All experiments are conducted on a server equipped with an AMD EPYC 7763 128-Core Processor, with four NVIDIA RTX 6000 Ada Generation GPUs.

\subsection{RQ1: Removal Robustness}
\label{sec:rq1}

\noindent \textbf{Robustness to Removal Attacks.} Table~\ref{tab:removal} summarizes the detection performance of watermarking methods under eleven removal attacks. We observe that existing schemes tend to resist certain attacks but fail against others. For instance, GS retains near-perfect TPRs following regeneration attacks, whereas its detection rate drops to zero under attacks that induce spatial misalignment (\eg, RAVEN and NFPA). Even GaussMarker, the strongest baseline overall, detects only $11.0\%$ of the watermarked images after Imprint-R. This limitation is a practical concern, as an adversary needs only one effective removal strategy; indeed, every baseline exhibits a TPR below $50\%$ against at least one of the evaluated attacks. In contrast, \method never falls below $68.9\%$ and attains the highest average TPR ($90.8\%$ vs. $76.9\%$ for GaussMarker).

Consistent with Section~\ref{sec:4.1}, evasion does not imply erasure. By restoring spatial correspondence through blind synchronization, \method reaches TPRs of $85.0\%$ and $74.8\%$ under RAVEN and NFPA, respectively, where most baselines have near-zero TPRs. \method also withstands direct manipulation of the watermark signal, with TPRs above $93\%$ under Imprint-R, UnMarker, and MarkNull-A, and the highest TPR under MarkNull ($77.7\%$). This robustness arises because verification relies on the carrier's relative structure rather than its absolute magnitude, allowing an attenuated signal to be detected as long as its structure is preserved. DAWN instead distorts this spectral structure through frequency-domain reconstruction and substantially degrades image fidelity (mean PSNR $15.72$\,dB, SSIM $0.397$). The resulting semantic shift compromises content-bound verification, reducing the TPR of \method to $68.9\%$, below those of several baselines (\eg, GS and TAG-WM).
\begin{figure*}[t]
    \centering
    \includegraphics{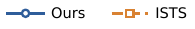}
    \par\vspace{-1pt}
    \begin{subfigure}[t]{0.246\linewidth}
        \centering
        \includegraphics[width=0.9\linewidth]{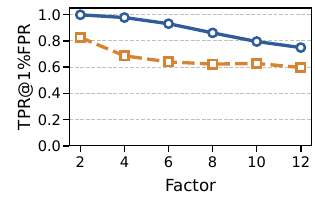}
        \caption{Brightness}
    \end{subfigure}
    \hfill
    \begin{subfigure}[t]{0.246\linewidth}
        \centering
        \includegraphics[width=0.9\linewidth]{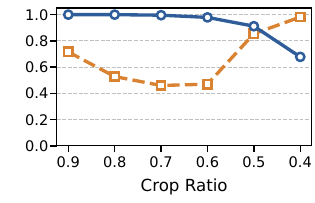}
        \caption{Random Crop}
    \end{subfigure}
    \hfill
    \begin{subfigure}[t]{0.246\linewidth}
        \centering
        \includegraphics[width=0.9\linewidth]{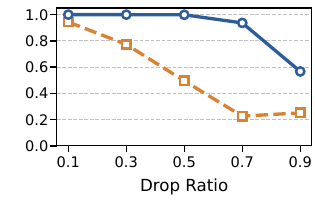}
        \caption{Random Drop}
    \end{subfigure}
    \hfill
    \begin{subfigure}[t]{0.246\linewidth}
        \centering
        \includegraphics[width=0.9\linewidth]{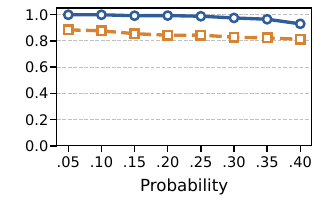}
        \caption{Salt \& Pepper}
    \end{subfigure}

    \par\smallskip

    \begin{subfigure}[t]{0.246\linewidth}
        \centering
        \includegraphics[width=0.9\linewidth]{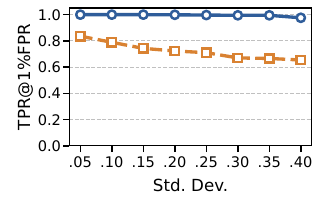}
        \caption{Gaussian Noise}
    \end{subfigure}
    \hfill
    \begin{subfigure}[t]{0.246\linewidth}
        \centering
        \includegraphics[width=0.9\linewidth]{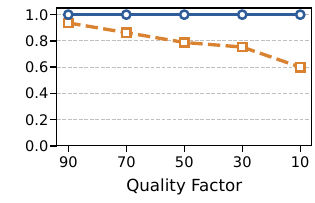}
        \caption{JPEG Compression}
    \end{subfigure}
    \hfill
    \begin{subfigure}[t]{0.246\linewidth}
        \centering
        \includegraphics[width=0.9\linewidth]{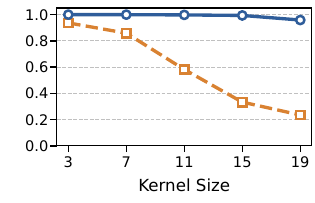}
        \caption{Median Blur}
    \end{subfigure}
    \hfill
    \begin{subfigure}[t]{0.246\linewidth}
        \centering
        \includegraphics[width=0.9\linewidth]{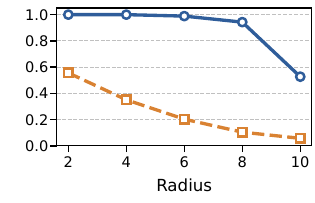}
        \caption{Gaussian Blur}
    \end{subfigure}
    \caption{Watermark detection rates under eight common image distortions at varying strengths.}
    \label{fig:distortion}
\end{figure*}

\noindent \textbf{Robustness to Common Distortions.} We compare \method with ISTS~\cite{Zhu_2026_CVPR}, the only baseline designed to counter both removal and forgery attacks, using eight common distortions following prior work~\cite{an2024waves}. As detailed in Figure~\ref{fig:distortion}, \method outperforms ISTS in almost all evaluated settings. In particular, \method maintains detection rates above 93\% at all tested strengths of compression, noise, and median filtering. We find larger performance gaps for Gaussian blurring and random dropping (\eg, a TPR of 98.9\% vs. 20.3\% at a blur radius of 6). In particular, the apparent recovery in ISTS's detection rate under severe cropping reflects increased false positives rather than enhanced robustness. 
At higher distortion levels, substantial changes in semantic features may compromise content-bound verification and thus limit \method's robustness; however, reliance on these features also underpins its resistance to forgery.

\begin{figure}[t]
    \centering
    \begin{subfigure}[t]{0.494\linewidth}
        \centering
        \includegraphics[width=0.9\linewidth]{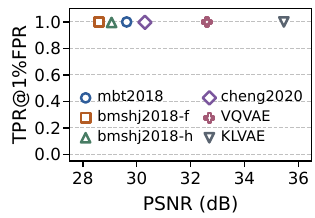}
        \caption{VAE Compression Attacks.}
        \label{fig:vae_compress}
    \end{subfigure}
    \begin{subfigure}[t]{0.494\linewidth}
        \centering
        \includegraphics[width=0.9\linewidth]{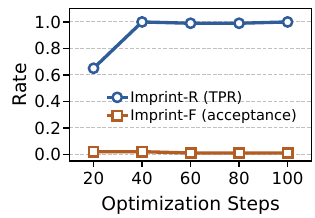}
        \caption{Imprint Attacks.}
        \label{fig:imprint}
    \end{subfigure}
    \caption{Watermark detection ($\uparrow$) under VAE compression and Imprint-R, and forgery acceptance ($\downarrow$) under Imprint-F.} 
    \label{fig:malicious-attacks}
\end{figure}

\noindent \textbf{Robustness to VAE-based Attacks.} We consider two VAE-based threats, lossy compression and encoder backdoors. Following prior work~\cite{an2024waves}, we reconstruct watermarked images with six pretrained autoencoders: mbt2018~\cite{yang2020improving}, bmshj2018-f/h~\cite{ballé2018variational}, cheng2020~\cite{cheng2020learned}, VQVAE~\cite{esser2021taming}, and KL-VAE~\cite{rombach2022high}, and measure reconstruction quality by PSNR. As shown in Figure~\ref{fig:vae_compress}, the six reconstructions span PSNRs from roughly $28$ to $36$ dB, and the lowest TPR among them is $99.6\%$, essentially unchanged across the range. We attribute this resilience to our content-binding mechanism, which leverages high-level semantic information that is less sensitive to such distortions.

We further consider GhostVAE~\cite{liu2026robust}, a backdoor-based removal attack that induces latent sign flips in response to a predefined trigger. \method detects $99.9\%$ of watermarked images even after the backdoor is activated, compared with $100\%$ for the original encoder. Although GhostVAE manipulates the encoded latent, the semantic features used for content binding are extracted independently of the compromised encoder. This observation underlines the benefit of incorporating image-level information for watermark verification.
\subsection{RQ2: Forgery Resistance}
\label{sec:rq2}

Table~\ref{tab:forgery} reports the forgery acceptance rate of each scheme. In all four attacks, the adversary's proxy model is the target model itself ($\Theta_{\mathcal{A}} = \Theta$), the strongest setting. The eleven content-independent baselines, all schemes except SemBind, SEAL, and ISTS, are highly susceptible to forgery, as a transplanted watermark pattern is accepted regardless of image content. In particular, Imprint-F achieves at least $85\%$ against these schemes. The three content-dependent schemes resist forgery better, yet SemBind and ISTS still fail against Reprompt (\ie, $49.4\%$) and VAE-F (\ie, $44.6\%$), respectively. Both bind the watermark to a coarse semantic representation, so a forged image only needs to fall within the same region, whether by regenerating similar content or by optimizing the latent from which the representation is derived. In contrast, \method keeps this rate at or below $2.3\%$ across all four attacks, and it stays below $1\%$ as the number of optimization steps increases to 100 (Figure.~\ref{fig:imprint}). Although SEAL is lower still at $0.1\%$ on average, it detects only $3.1\%$ of watermarked images under removal attacks (Table~\ref{tab:removal}). Overall, these results demonstrate that \method provides strong forgery resistance without sacrificing clean detection or removal robustness.

\begin{table}[t]
\centering
\small
\setlength{\tabcolsep}{3.2pt}
\renewcommand{\arraystretch}{1.1}
\caption{Comparison of watermarking methods under forgery attacks. Lower acceptance rates indicate stronger resistance.}
\label{tab:forgery}
\begin{tabular}{@{}lccccc@{}}
\toprule
\textbf{Methods}
& PnP
& Reprompt
& VAE-F
& Imprint-F
& \textbf{Avg.} \\
\midrule
TR~\cite{wen2023tree}                  & 0.620 & 0.695 & 0.531 & 0.970 & 0.704 \\
Ring-ID~\cite{ci2024ringid}            & 0.930 & 0.881 & 0.827 & 1.000 & 0.910 \\
Shallow~\cite{lishallow}                & 0.260 & 0.250 & 0.006 & 0.850 & 0.342 \\
HSTR~\cite{lee2025semantic}            & 0.220 & 0.656 & 0.188 & 0.990 & 0.514 \\
HSQR~\cite{lee2025semantic}            & 0.990 & 0.901 & 0.972 & 1.000 & 0.966 \\
GS~\cite{yang2024gaussian}             & 1.000 & 0.797 & 1.000 & 1.000 & 0.949 \\ 
T2S~\cite{yang2025t2smark}             & 1.000 & 0.970 & 1.000 & 1.000 & 0.993 \\ 
TAG-WM~\cite{chen2025tag}              & 1.000 & 0.913 & 1.000 & 1.000 & 0.978 \\ 
GaussMarker~\cite{li2025gaussmarker}   & 0.310 & 0.964 & 0.668 & 0.980 & 0.731 \\
PRCW~\cite{gunn2025an}                 & 0.400 & 0.336 & 0.162 & 0.990 & 0.472 \\
SPH~\cite{hu2026spherical}             & 0.960 & 0.709 & 0.809 & 1.000 & 0.870 \\ 
SemBind~\cite{zhang2026sembind} & 0.020 & 0.494 & 0.011 & 0.020 & 0.136\\ 
SEAL~\cite{arabi2025seal}          & \textbf{0.000} & \textbf{0.003} & \textbf{0.000} & \textbf{0.000} & \textbf{0.001}\\ 
ISTS~\cite{Zhu_2026_CVPR}              & \underline{0.010} & 0.245 & 0.446 & 0.050 & 0.188 \\ 
\midrule
\rowcolor{green!7}
\method (\textbf{Ours}) & \underline{0.010} & \underline{0.023} & \underline{0.004} & \underline{0.010} & \underline{0.012}\\
\bottomrule
\end{tabular}
\end{table}

\subsection{RQ3: Adaptive Security}
\label{sec:rq3}

\noindent \textbf{\textsc{Untether}: Adaptive Watermark Removal.} We further assess \method against adaptive removal attacks that target its synchronization mechanism. We assume the adversary knows the synchronization template but has neither the secret key nor access to the verifier. Each attack applies a fixed $16$-pixel circular shift along both axes and then adds one of four perturbation candidates. The three variants in Table~\ref{tab:untether} differ only in how they select from this set. B0 chooses at random, so it does not use watermark knowledge. B1 suppresses the template evidence, whereas B2 induces a false alignment of the recovered latent, both using scoring of the candidate with the known template alone. \method retains a TPR of at least $86\%$ across all three variants. Relative to random selection (B0), B1 and B2 reduce TPR by five and six points, respectively. These results suggest that the remaining template evidence suffices to guide alignment in most images, while keyed phase confirmation helps reject incorrect shifts.


\begin{table}[t]
\centering
\small
\caption{Watermark detection under \textsc{Untether}.}
\label{tab:untether}
\begin{tabular}{@{}lr@{}}
\toprule
\textbf{Attack variant} & \textbf{TPR} $\uparrow$ \\
\midrule
\textbf{B0}\enspace Random candidate & 92/100 (92\%) \\
\textbf{B1}\enspace Min-template selection & 87/100 (87\%) \\
\textbf{B2}\enspace Max-gap selection & 86/100 (86\%) \\
\bottomrule
\end{tabular}
\end{table}



\noindent \textbf{\textsc{Retether}: Adaptive Content Forgery.} We consider an adversary who adds an object to a watermarked image while leaving its main subject and scene intact. If the watermark is still detected, the SP cannot distinguish the edited image from its own output. Without access to the user's prompt, the adversary generates four edited candidates per source image and submits one according to the knowledge level of each setting. A0 selects the first candidate as a knowledge-free baseline. A1 ranks candidates by cosine similarity to the source in the DINOv3 CLS space, and A2 applies the same ranking in the PCA/ZCA space of \method. Table~\ref{tab:retether} shows that forgery acceptance rises from $35\%$ under A0 to $39\%$ under A2. The increase indicates limited benefit from knowledge of the semantic feature pipeline. One possible explanation is that A2's criterion captures only the semantic side of $\Lambda_k$; the carrier side depends on $\mathbf{Q}_k$ and cannot be evaluated without the key. However, forgery resistance weakens under localized edits even at A0, with roughly a third accepted, because the semantic representation must be invariant to distortion, and that invariance extends to such edits.

\begin{table}[t]
\centering
\small
\caption{Forgery acceptance under \textsc{Retether}.}
\label{tab:retether}
\begin{tabular}{@{}lr@{}}
\toprule
\textbf{Selection rule} & \textbf{Forgery acceptance $\downarrow$} \\
\midrule
\textbf{A0}\enspace First-prompt candidate & 35/100 (35\%) \\
\textbf{A1}\enspace DINOv3 CLS cosine (1024-D) & 36/100 (36\%) \\
\textbf{A2}\enspace PCA/ZCA cosine (32-D) & 39/100 (39\%) \\
\bottomrule
\end{tabular}
\end{table}





\begin{takeawaybox}{}
\textbf{Security Implications.} Although \method remains robust to template-aware removal, roughly one-third of localized edits that preserve the main subject and scene are verified. Thus, a detected watermark attests to provenance rather than integrity, which requires other evidence.
\end{takeawaybox}
\subsection{RQ4: Fidelity and Generalization}
\label{sec:rq4}
\begin{figure}[ht]
    \centering
    \includegraphics[width=\linewidth]{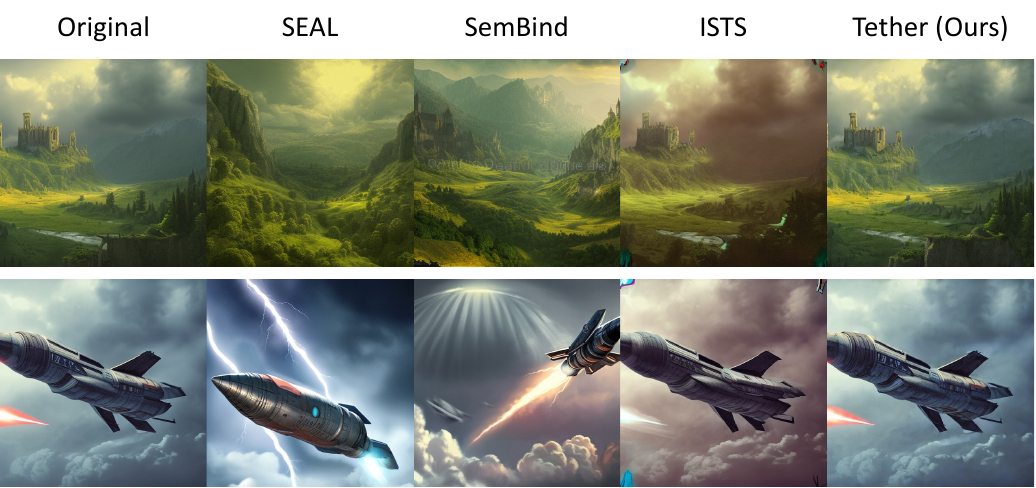}
    \caption{Qualitative comparison of watermarked images.}
    \label{fig:visual}
\end{figure}

\noindent \textbf{Visual Fidelity and Generation Quality.} Table~\ref{tab:quality} presents a quantitative comparison across watermarking methods. \method achieves the best PSNR, SSIM, and LPIPS among the evaluated schemes, indicating smaller deviations from the unwatermarked output. It reaches $26.69$\,dB in PSNR and $0.085$ in LPIPS, against $18.08$\,dB and $0.349$ for ISTS, the strongest baseline on these metrics. For generation quality, \method{} has the lowest FID ($23.64$) while matching the highest CLIP score ($0.277$), so the fidelity gain does not come at the expense of text-image alignment. In Figure~\ref{fig:visual}, several baselines depart noticeably from the unwatermarked references, whereas \method{} more faithfully preserves scene composition and fine-grained detail.


\begin{table}[t]
\centering
\small
\setlength{\tabcolsep}{4pt}
\renewcommand{\arraystretch}{1.1}
\caption{Image quality and fidelity of watermarked images.}
\label{tab:quality}
\begin{tabular}{@{}l*{4}{c}P{1.1cm}@{}}
\toprule
\textbf{Methods}
& PSNR $\uparrow$ 
& SSIM $\uparrow$ 
& LPIPS $\downarrow$ 
& FID $\downarrow$ 
& CLIP $\uparrow$ \\
\midrule
TR~\cite{wen2023tree}                  & 15.23 & 0.586 & 0.438 & \underline{42.88} & \textbf{0.277} \\
GS~\cite{yang2024gaussian}             & 8.92 & 0.316 & 0.752 & 57.79 & 0.274 \\
SemBind~\cite{zhang2026sembind}        & 9.51 & 0.327 & 0.719 & 49.86 & 0.273 \\
SEAL~\cite{arabi2025seal}              & 9.76 & 0.331 & 0.717 & 51.17 & \underline{0.276} \\
ISTS~\cite{Zhu_2026_CVPR}              & \underline{18.08} & \underline{0.704} & \underline{0.349} & 46.02 & 0.258 \\
\midrule 	
\rowcolor{green!7} 
\method \textbf{(Ours)}   & \textbf{26.69} & \textbf{0.883} & \textbf{0.085} & \textbf{23.64} & \textbf{0.277} \\
\bottomrule
\end{tabular}
\end{table}			


\noindent \textbf{Generalization to Flow-Matching Models.} To assess the broader applicability of \method, we extend our evaluation to three representative flow-matching models with DiT backbones~\cite{peebles2023scalable}: FLUX.1~\cite{flux2024}, FLUX.2~\cite{flux-2-2025}, and SD3.5 Medium~\cite{esser2024scaling, stabilityai2024sd35large}. Despite differences in network architectures and latent channel counts, \method supports the generation and inversion procedures of each model without modifying the underlying watermarking mechanism. As shown in Table~\ref{tab:ditmodel}, \method attains a TPR of 100\% on the models while preserving high image fidelity (\eg, a PSNR of 32.51\,dB and an LPIPS of 0.0299 on FLUX.1). 

\begin{table}[t]
    \centering
    \small
    \setlength{\tabcolsep}{3.5pt}
    \renewcommand{\arraystretch}{1.}
    \caption{Generalization of \method to flow-matching models.}
    \label{tab:ditmodel}
    \begin{tabular}{@{}lccc@{}}
        \toprule
        \textbf{Model}
        & TPR
        & PSNR $\uparrow$
        & LPIPS $\downarrow$ \\
        \midrule
        FLUX.1       & 1.000 & 32.51 & 0.0299 \\
        FLUX.2       & 1.000 & 30.98 & 0.0160 \\
        SD3.5 Medium & 1.000 & 27.32 & 0.0552 \\
        \bottomrule
    \end{tabular}
\end{table}

\noindent \textbf{Computational Cost.} Table~\ref{tab:runtime} compares per-image runtimes for \method and three content-dependent baselines. Generation time includes sampling and watermark embedding. We measure verification time from image receipt until the verifier decides whether the image contains a watermark. Among the four schemes, \method has the shortest generation time ($2.69$\,s). Its second pass reuses the latent saved at the anchor step and repeats only the last five denoising steps. Verification takes $1.80$\,s on average, within the range observed for the baselines, though longer than for ISTS, which inverts only to its selected injection timestep. \method also avoids the task-specific model training required by all three baselines.

\begin{table}[t]
    \centering
    \caption{Computational cost of content-dependent watermarking schemes in seconds per image, measured with batch size one. Training-free indicates no task-specific training.}
    \label{tab:runtime}
    \small
    \begin{tabular}{@{}lcccc@{}}
        \toprule
        \textbf{Method} & \textbf{Training-free}
        & {\textbf{Gen.}} & {\textbf{Verif.}} & {\textbf{Total}} \\
        \midrule
        SemBind~\cite{zhang2026sembind}  & $\times$ & 2.87 & 1.79 & 4.66 \\
        SEAL~\cite{arabi2025seal} & $\times$ & 4.49 & 2.90 & 7.39 \\
        ISTS~\cite{Zhu_2026_CVPR} & $\times$ & 4.57 & \textbf{0.56} & 5.13 \\
        \midrule
        \rowcolor{green!7} \method (\textbf{Ours}) & $\checkmark$ & \textbf{2.69} & 1.80 & \textbf{4.49} \\
        \bottomrule
    \end{tabular}
\end{table}
\subsection{Ablation Studies}
\label{sec:ablation}
 
\noindent\textbf{Impact of Synchronization.}
Table~\ref{tab:sync_ablation} demonstrates the importance of synchronization in watermark verification under spatial misalignment. Without synchronization, the TPR drops to about $1\%$ under all three geometric distortions and below $8\%$ under NFPA and RAVEN, as misalignment disrupts carrier extraction at the keyed frequencies. Consistent with the findings in Section~\ref{sec:4.1}, our synchronization mechanism restores TPR to at least 74.8\% across all five settings without access to the initial noise. Under Regen, which preserves the spatial layout, \method maintains a TPR of $100\%$ both with and without synchronization, indicating that this mechanism does not compromise detection.

\begin{table}[t]
\centering
\small
\setlength{\tabcolsep}{3.5pt}
\caption{Effect of synchronization on watermark detection. The geometric distortions are a 32-pixel shift, a random $80\%$-area crop resized to the original resolution, and a $10^\circ$ rotation.}
\label{tab:sync_ablation}
\begin{tabular}{@{}lcccccc@{}}
\toprule
\multirow{2}{*}{\textbf{Setting}} & \multicolumn{3}{c}{\textbf{Geometric Distortions}} & \multicolumn{3}{c}{\textbf{Removal Attacks}} \\
\cmidrule(lr){2-4} \cmidrule(lr){5-7}
& Shift & Crop & Rotate & NFPA & RAVEN & Regen \\
\midrule
w/o Sync. & 0.010 & 0.011 & 0.010 & 0.077 & 0.038 & 1.000 \\
w/ Sync. & 0.908 & 0.757 & 0.919 & 0.748 & 0.850 & 1.000 \\
\bottomrule
\end{tabular}
\end{table}

\begin{table}[t]
    \centering
    \caption{Effect of two-pass refinement.}
    \label{tab:two_pass}
    \small
    \setlength{\tabcolsep}{4pt}
    \begin{tabular}{@{}lcccc@{}}
        \toprule
        \multirow{2}{*}{\textbf{Setting}}
        & \multicolumn{2}{c}{\textbf{Semantic Consistency}}
        & \multirow{2}{*}{\textbf{Score} $\Lambda_k$}
        & \multirow{2}{*}{\textbf{PSNR}} \\
        \cmidrule(lr){2-3}
        & Mean & 5th Pctl. & & \\
        \midrule
        One-pass & 0.912 & 0.791 & 0.903 & 26.67 \\
        Two-pass & \textbf{0.995} & \textbf{0.982}
                 & \textbf{0.982} & 26.66\\
        \bottomrule
    \end{tabular}
\end{table}
\noindent\textbf{Effectiveness of Two-Pass Refinement.} We compare one- and two-pass embeddings in terms of semantic consistency, measured as $\cos(\mathbf{s}_0,\mathcal{S}(x_1))$ and $\cos(\mathbf{s}_1,\mathcal{S}(x_2))$, respectively. Since $\mathbf{s}_0$ is derived from the predicted clean latent at the anchor step, it may not fully capture the semantics of the final image. As shown in Table~\ref{tab:two_pass}, two-pass refinement considerably improves semantic consistency, raising its $5$th percentile from $0.791$ to $0.982$. The average verification score also increases, while PSNR changes only marginally, indicating stronger content binding with little change in image fidelity.

\begin{figure}[t]
    \centering
    \begin{subfigure}[t]{0.494\linewidth}
        \centering
        \includegraphics[width=0.9\linewidth]{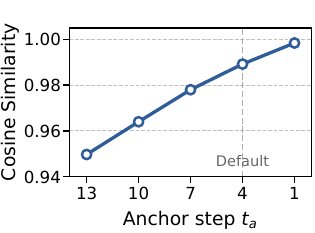}
        \caption{Semantic consistency.}
        \label{fig:anchor_step}
    \end{subfigure}
    \hfill
    \begin{subfigure}[t]{0.494\linewidth}
        \centering
        \includegraphics[width=0.9\linewidth]{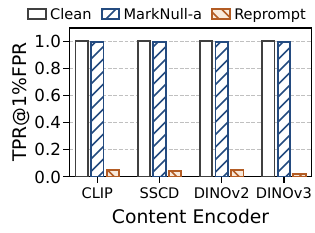}
        \caption{Encoder generalization.}
        \label{fig:encoder}
    \end{subfigure}
    \caption{Ablation studies on content binding.}
    \label{fig:ablation}
\end{figure}

\noindent \textbf{Effect of the Anchor Step $t_a$.}
Figure~\ref{fig:anchor_step} reports the cosine similarity between the semantic representation extracted at $t_a$ and that of the final image, computed along unwatermarked denoising trajectories. Similarity increases as $t_a$ decreases, from $0.950$ at $t_a = 13$ to $0.998$ at $t_a = 1$, since the predicted clean latent progressively approaches the final image. A smaller $t_a$, however, shortens the window available for carrier injection. We find that spreading the carrier over several steps yields higher detection rates than injecting it at a single step, as the per-step bound $\beta_t$ keeps each update small while the carrier accumulates. We therefore use a five-step injection window and set $t_a = 4$, which attains a semantic consistency of $0.989$.

\noindent \textbf{Generalization across Content Encoders.} 
We further examine whether the effectiveness of content binding depends on the choice of encoder by replacing DINOv3 with CLIP~\cite{radford2021learning}, SSCD~\cite{pizzi2022self}, and DINOv2~\cite{oquab2024dinov2}. For each alternative, we refit the PCA and ZCA transforms and recalibrate the verification threshold at a $1\%$ FPR, with all other hyperparameters fixed. In all four cases, TPRs on clean images and under MarkNull-A remain near-perfect (Figure~\ref{fig:encoder}). Meanwhile, the TPR under Reprompt does not exceed $5\%$ for any encoder. In particular, DINOv3 achieves the lowest value (\ie, $2.3\%$), which motivates its use as our default. These results suggest that content-binding generalizes beyond a single encoder.

\begin{figure}[t]
    \centering
    \begin{subfigure}[t]{0.495\linewidth}
        \centering
        \includegraphics[width=0.9\linewidth]{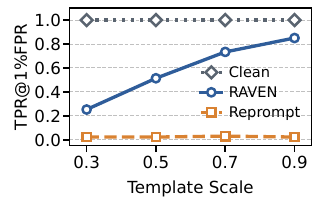}
        \caption{Watermark Detection.}
        \label{fig:abl-template-detection}
    \end{subfigure}
    \begin{subfigure}[t]{0.495\linewidth}
        \centering
        \includegraphics[width=0.9\linewidth]{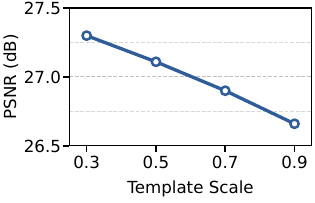}
        \caption{Image Fidelity.}
        \label{fig:abl-template-fidelity}
    \end{subfigure}
    \caption{Ablation studies on template scale.}
    \label{fig:abl-template}
\end{figure}

\noindent\textbf{Sensitivity to Synchronization Strength $\lambda_{\mathrm{sync}}$.} We investigate how $\lambda_{\mathrm{sync}}$ affects watermark detection and image fidelity. Figure~\ref{fig:abl-template-detection} shows that increasing $\lambda_{\mathrm{sync}}$ from $0.3$ to $0.9$ raises the TPR under RAVEN from $25\%$ to $85\%$. This improvement suggests that a stronger template facilitates the recovery of spatial alignment, enabling more reliable carrier extraction at the keyed frequencies. In contrast, the TPRs on clean images and under Reprompt remain nearly unchanged. In terms of image fidelity, the PSNR decreases by only $0.6$~dB over the same range (Figure~\ref{fig:abl-template-fidelity}). Given this favorable robustness--fidelity trade-off, we set $\lambda_{\mathrm{sync}}=0.9$ by default.

\section{Discussion}
\label{sec:discussion}

\subsection{Extending to Post-hoc Watermarking}
Although \method{} is designed for in-generation watermarking, post-hoc embedding is useful for images from models without built-in support and for images whose content-bound marks are invalidated by legitimate semantic edits (\eg, inpainting). This naturally extends to these scenarios, as its content-bound carrier is injected in the last five steps. We partially invert an image $x$ to the anchor step $t_a$ and resume denoising with template and carrier injection, binding the carrier directly to $\mathbf{s}=\mathcal{S}(x)$. As shown in Table~\ref{tab:posthoc}, post-hoc embedding achieves TPRs of $100\%$ on clean images and $99.0\%$ under CtrlRegen+, but only $2.5\%$ under Reprompt. Reconstruction alone (\ie, without embedding) exhibits FPRs of at most $1.3\%$, close to the target of $1\%$, indicating that detection stems from the embedded watermark. Overall, these results suggest that \method can be extended to post-hoc watermarking while retaining resistance to removal and forgery attacks, with a PSNR of $28.73$~dB relative to the input images.




\begin{table}[t]
    \centering
    \small
    \setlength{\tabcolsep}{4pt}
    \caption{Detection and fidelity in post-hoc watermarking.}
    \label{tab:posthoc}
    \begin{tabular}{@{}l
        >{\columncolor{cleanbg}}cccc@{}}
        \toprule
        \textbf{Setting}
        & Clean
        & CtrlRegen+ $\uparrow$
        & Reprompt $\downarrow$
        & PSNR $\uparrow$ \\
        \midrule
        Recon. only  & 0.013 & 0.003 & 0.000 & 33.65 \\
        Post-hoc     & 1.000 & 0.990 & 0.025 & 28.73 \\
        \bottomrule
    \end{tabular}
\end{table}

\subsection{Hardening Initial-Noise Watermarks}
\begin{figure}[t]
    \centering
    \includegraphics[width=0.6\linewidth]{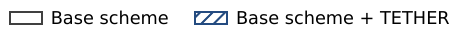}
    \par\vspace{-3pt}
    \includegraphics[width=0.9\linewidth]{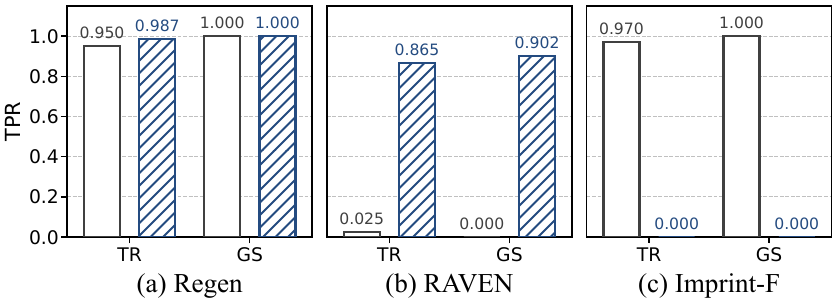}
    \caption{Hardening existing watermarks with \method.}
    \label{fig:tether_hardening}
\end{figure}

By embedding watermarks in the final denoising steps, \method can strengthen existing initial-noise schemes against removal and forgery without altering their original embedding procedures. Figure~\ref{fig:tether_hardening} illustrates this capability for two representative watermarking methods, TR and GS. Both retain their robustness to Regen while exhibiting markedly improved detection under RAVEN, with TPRs increasing to $86.5\%$ and $90.2\%$, respectively. More importantly, the acceptance rates of forged images produced by Imprint-F drop from $97.0\%$ and $100\%$ to zero after incorporating \method. These findings highlight the broader applicability of synchronization and content binding as complementary mechanisms for securing existing watermarking schemes.

\subsection{Limitations}
\noindent\textbf{Verification and Cost.} We observe that weak template evidence can impair alignment and lower detection rates. After alignment, verification relies on semantic consistency, so forged samples produced by localized edits are accepted when they preserve the main subject and scene (\S\ref{sec:rq3}). At the other extreme, distortions such as DAWN shift the semantic representation far enough to lower detection. During embedding, two-pass refinement improves semantic consistency and verification scores at the cost of five additional denoising steps. During extraction, synchronization adds a translation search over the template frequencies, and scale or rotation recovery restores the received image before a second inversion.

\noindent\textbf{Excluded Attacks.} Our evaluation excludes three attacks. WMCopier~\cite{dong2025wmcopier} learns the distribution of post-hoc watermarks and does not transfer to in-generation schemes. Averaging attacks~\cite{yang2024can} rely on a watermark pattern shared across images, whereas \method's carriers vary with image content, and access to the shared synchronization template alone does not reliably bypass verification (\S\ref{sec:rq3}). WRATH~\cite{Jiang2026WRATHTW} has no public implementation; the original study reports successful removal and forgery against TR and GS, both content-independent, so how \method's content-dependent carriers affect its robustness to WRATH remains untested.

\section{Related Work}
\subsection{AI-Generated Image Watermarking}
Digital watermarking~\cite{cox2008digital} has evolved from handcrafted spatial-~\cite{li2009generalization} and frequency-domain~\cite{al2007combined} schemes to learning-based frameworks~\cite{zhu2018hidden,tancik2020stegastamp,bui2023rosteals,sander2025watermark}. 
With the advent of T2I models, research expanded from post-hoc watermarking of existing images to embedding watermarks during synthesis, through either generator fine-tuning or latent modification. \noindent \textbf{Post-hoc and Fine-tuning-based Watermarking.} Post-hoc methods embed watermarks into images after generation, operating independently of the generative process. Fine-tuning-based methods instead update the generator's weights, from the VAE decoder~\cite{Fernandez2023, kim2024wouaf,xiong2023flexible} to the denoising U-Net~\cite{feng2024aqualora,wang2025sleepermark}, so that generated images inherently carry the watermark. The latter, however, requires retraining for every target model.


\noindent \textbf{In-generation Watermarking.} In-generation methods operate directly on latent representations, modifying the initial noise or intermediate denoising latents without altering model parameters. Fourier-based approaches imprint key-defined patterns onto the latent frequency spectrum~\cite{wen2023tree,ci2024ringid,lee2025semantic}, and later work explores injection at an intermediate denoising step~\cite{lishallow}. Another line of work encodes watermark messages through noise sampling, preserving the Gaussian distribution of the initial noise~\cite{yang2024gaussian,yang2025t2smark,gunn2025an,hu2026spherical}. In addition, GaussMarker~\cite{li2025gaussmarker} adopts dual-domain embedding to improve adversarial robustness, while TAG-WM~\cite{chen2025tag} enables tamper localization through joint watermark sampling. 

Content-dependent watermarking~\cite{deguillaume2003secure, lu2004content, lu2005towards} incorporates semantic information
into the embedding process to enhance watermark security. SEAL~\cite{arabi2025seal} and SemBind~\cite{zhang2026sembind} derive watermark patterns from semantics specified before generation to mitigate forgery, whereas ISTS~\cite{Zhu_2026_CVPR} selects the injection timestep and location based on image semantics to resist both removal and forgery. Beyond carrier design, other approaches improve watermark extraction through learned components. CoSDA~\cite{fang2025cosda} and ROAR~\cite{wang2025roar} reduce inversion errors, while SynTag~\cite{fang2025syntag} corrects geometric distortions. In contrast, \method combines image-derived semantic binding with blind synchronization to address removal and forgery without additional training.

\subsection{Watermark Removal and Forgery Attacks}
\noindent\textbf{Removal Attacks.} Removal attacks vary in their underlying mechanisms and assumed adversarial capabilities. Given only watermarked images, regeneration attacks reconstruct them using generative models~\cite{zhao2024invisible,an2024waves,liu2025image}, adversarial attacks optimize perturbations in pixel or latent space~\cite{kassis2025unmarker,jain2025forging,muller2025black,cao2026marknull}, and projection-based attacks leverage natural-image priors in the frequency and semantic domains~\cite{meshram2026lowcompute}. Recent attacks induce spatial misalignment through optical-flow warping or novel-view synthesis~\cite{qiufuture,shamshad2026raven}, disrupting extraction. Other attacks rely on additional information or model access, exploiting publicly available VAEs to train surrogate detectors against TR~\cite{lin2025crack}, multiple watermarked samples to infer PRC detection boundaries~\cite{lee2025removal}, observable robustness characteristics to recover watermark patterns~\cite{Jiang2026WRATHTW}, or backdoored VAE encoders to manipulate detectability upon trigger activation~\cite{liu2026robust}.

\noindent\textbf{Forgery Attacks.} Existing forgery attacks exploit watermarked samples, auxiliary models, or observable robustness characteristics to reconstruct or transfer watermark signals. Adversaries with access to multiple samples can recover fixed patterns (\eg, TR) through image averaging~\cite{yang2024can} or learn the distribution of post-hoc watermarks~\cite{dong2025wmcopier}. Auxiliary models enable forgery from even a single watermarked image. For post-hoc schemes, an image preference model guides pixel-space optimization~\cite{souvcek2025transferable}, whereas for in-generation schemes, open-source proxies facilitate watermark transplantation through reprompting, latent optimization, or regeneration~\cite{muller2025black,jain2025forging,zhu2025optimization}. However, the mismatch between proxy and target models introduces inherent geometric distortions in the latent space~\cite{lee2026rethinking}. An alternative approach uses the robustness properties of watermarks to infer embedded patterns without prior knowledge of the target scheme~\cite{Jiang2026WRATHTW}.



\section{Conclusion}
We present \method, an in-generation watermarking scheme for diffusion models that addresses both watermark removal and forgery. Crucially, we find that correcting spatial offsets in the recovered latents largely restores detection, indicating that the embedded signals remain present in many images initially classified as unwatermarked. \method therefore uses a predefined synchronization template to guide latent alignment before extraction. It also derives watermark carriers from image semantics, allowing the verifier to check whether the extracted signal is consistent with the received image's content. Across eleven removal and four forgery attacks, \method maintains high detection rates on watermarked images and rarely accepts forged images. Furthermore, we extend \method to post-hoc image watermarking and integrate its components into existing initial-noise schemes to strengthen them against both threats. We hope this work encourages closer integration of synchronization and content binding in diffusion watermarking systems for reliable provenance verification.










\cleardoublepage
\appendix


\bibliographystyle{plainurl}
\bibliography{reference}

@inproceedings{zhao2025sok,
  title={Sok: Watermarking for ai-generated content},
  author={Zhao, Xuandong and Gunn, Sam and Christ, Miranda and Fairoze, Jaiden and Fabrega, Andres and Carlini, Nicholas and others},
  booktitle={IEEE S\&P},
  pages={2621--2639},
  year={2025},
  organization={IEEE}
}

@article{westerlund2019emergence,
  title={The emergence of deepfake technology: A review},
  author={Westerlund, Mika},
  journal={Technology Innovation Management Review},
  volume={9},
  number={11},
  year={2019}
}

@misc{usbiden2024,
  title = {Executive order on the safe, secure, and trustworthy development and use of artificial intelligence},
  author = {Joseph R. Biden},
  howpublished = {\url{https://www.whitehouse.gov/briefing-room/presidential-actions/2023/10/30/executive-order-on-the-safe-secure-and-trustworthy-development-and-use-of-artificial-intelligence/}},
  year = {2023},
  note = {Accessed: 2024-09-24}
}

@misc{eupolicy2024,
  title = {Artificial Intelligence Act: Regulation (EU) 2024/1689 of the European Parliament and of the Council},
  author = {European Union},
  howpublished = {\url{https://eur-lex.europa.eu/legal-content/EN/TXT/?uri=CELEX:32024R1689}},
  month = {June},
  year = {2024},
  note = {Accessed: 2026-12-31}
}

@misc{uscalaw2024,
  title = {California Assembly Bill AB-3211 California Digital Content Provenance Standards},
  author = {California State Legislature},
  howpublished = {\url{https://legiscan.com/CA/text/AB3211/id/2984195}},
  month = {February},
  year = {2024},
  note = {Accessed: 2026-12-31}
}

@article{jaidka2025misinformation,
  title={Misinformation, disinformation, and generative AI: Implications for perception and policy},
  author={Jaidka, Kokil and Chen, Tsuhan and Chesterman, Simon and Hsu, Wynne and Kan, Min-Yen and Kankanhalli, Mohan and Lee, Mong Li and others},
  journal={Digital Government: Research and Practice},
  volume={6},
  number={1},
  pages={1--15},
  year={2025},
  publisher={ACM New York, NY}
}

@article{gowal2025synthid,
  title={SynthID-Image: Image watermarking at internet scale},
  author={Gowal, Sven and Bunel, Rudy and Stimberg, Florian and Stutz, David and Ortiz-Jimenez, Guillermo and Kouridi, Christina and Vecerik, Mel and Hayes, Jamie and Rebuffi, Sylvestre-Alvise and Bernard, Paul and others},
  journal={arXiv preprint arXiv:2510.09263},
  year={2025}
}

@misc{aws2024watermark,
  author       = {{Amazon Web Services}},
  title        = {Watermark detection for {Amazon Titan Image Generator} now available in {Amazon Bedrock}},
  year         = {2024},
  month        = apr,
  url          = {https://aws.amazon.com/about-aws/whats-new/2024/04/watermark-detection-amazon-titan-image-generator-bedrock/},
  howpublished = {\url{https://aws.amazon.com/about-aws/whats-new/2024/04/watermark-detection-amazon-titan-image-generator-bedrock/}},
  note         = {Accessed: 2026-12-31}
}

@article{al2007combined,
  title={Combined DWT-DCT digital image watermarking},
  author={Al-Haj, Ali},
  journal={Journal of Computer Science},
  volume={3},
  number={9},
  pages={740--746},
  year={2007}
}

@article{li2009generalization,
  title={A generalization of LSB matching},
  author={Li, Xiaolong and Yang, Bin and Cheng, Daofang and Zeng, Tieyong},
  journal={IEEE SPL},
  volume={16},
  number={2},
  pages={69--72},
  year={2009},
  publisher={IEEE}
}

@inproceedings{karamolegkou2023copyright,
  title={Copyright violations and large language models},
  author={Karamolegkou, Antonia and Li, Jiaang and Zhou, Li and S{\o}gaard, Anders},
  booktitle={EMNLP},
  pages={7403--7412},
  year={2023}
}

@book{cox2008digital,
  title={Digital watermarking},
  author={Cox, Ingemar J. and Miller, Matthew L. and Bloom, Jeffrey A. and Fridrich, Jessica and Kalker, Ton},
  year={2008},
  publisher={Morgan Kaufmann Publishers}
}

@inproceedings{zhu2018hidden,
  title={Hidden: Hiding data with deep networks},
  author={Zhu, Jiren and Kaplan, Russell and Johnson, Justin and Fei-Fei, Li},
  booktitle={ECCV},
  pages={682--697},
  year={2018},
  organization={Springer}
}

@inproceedings{tancik2020stegastamp,
  title={Stegastamp: Invisible hyperlinks in physical photographs},
  author={Tancik, Matthew and Mildenhall, Ben and Ng, Ren},
  booktitle={CVPR},
  pages={2114--2123},
  year={2020},
  organization={IEEE}
}

@inproceedings{bui2023rosteals,
  title={Rosteals: Robust steganography using autoencoder latent space},
  author={Bui, Tu and Agarwal, Shruti and Yu, Ning and Collomosse, John},
  booktitle={CVPR},
  pages={933--942},
  year={2023},
  organization={IEEE}
}

@inproceedings{wang2025sleepermark,
  title={Sleepermark: Towards robust watermark against fine-tuning text-to-image diffusion models},
  author={Wang, Zilan and Guo, Junfeng and Zhu, Jiacheng and Li, Yiming and Huang, Heng and Chen, Muhao and Tu, Zhengzhong},
  booktitle={CVPR},
  pages={8213--8224},
  year={2025},
  organization={IEEE}
}

@inproceedings{xiong2023flexible,
  title={Flexible and secure watermarking for latent diffusion model},
  author={Xiong, Cheng and Qin, Chuan and Feng, Guorui and Zhang, Xinpeng},
  booktitle={ACM MM},
  pages={1668--1676},
  year={2023}
}

@inproceedings{kim2024wouaf,
  title={Wouaf: Weight modulation for user attribution and fingerprinting in text-to-image diffusion models},
  author={Kim, Changhoon and Min, Kyle and Patel, Maitreya and Cheng, Sheng and Yang, Yezhou},
  booktitle={CVPR},
  pages={8974--8983},
  year={2024},
  organization={IEEE}
}

@article{deguillaume2003secure,
  title={Secure hybrid robust watermarking resistant against tampering and copy attack},
  author={Deguillaume, Fr{\'e}d{\'e}ric and Voloshynovskiy, Sviatoslav and Pun, Thierry},
  journal={Signal Processing},
  volume={83},
  number={10},
  pages={2133--2170},
  year={2003},
  publisher={Elsevier}
}

@inproceedings{lu2004content,
  title={Content-dependent multipurpose watermarking resistant against generalized copy attack},
  author={Lu, Chun-Shien and Hsu, Chao-Yong},
  booktitle={ICME},
  volume={3},
  pages={2039--2042},
  year={2004},
  organization={IEEE}
}

@article{lu2005towards,
  title={Towards robust image watermarking: combining content-dependent key, moment normalization, and side-informed embedding},
  author={Lu, Chun-Shien},
  journal={Signal Processing: Image Communication},
  volume={20},
  number={2},
  pages={129--150},
  year={2005},
  publisher={Elsevier}
}

@inproceedings{wen2023tree,
 title = {Tree-Rings Watermarks: Invisible Fingerprints for Diffusion Images},
 author = {Wen, Yuxin and Kirchenbauer, John and Geiping, Jonas and Goldstein, Tom},
 booktitle = {NeurIPS},
 volume = {36},
 pages = {58047--58063},
 year = {2023}
}

@inproceedings{ci2024ringid,
  title={Ringid: Rethinking tree-ring watermarking for enhanced multi-key identification},
  author={Ci, Hai and Yang, Pei and Song, Yiren and Shou, Mike Zheng},
  booktitle={ECCV},
  pages={338--354},
  year={2024},
}

@inproceedings{yang2024gaussian,
  title={Gaussian shading: Provable performance-lossless image watermarking for diffusion models},
  author={Yang, Zijin and Zeng, Kai and Chen, Kejiang and Fang, Han and Zhang, Weiming and Yu, Nenghai},
  booktitle={CVPR},
  pages={12162--12171},
  year={2024},
  organization={IEEE}
}

@inproceedings{gunn2025an,
  title={An Undetectable Watermark for Generative Image Models},
  author={Sam Gunn and Xuandong Zhao and Dawn Song},
  booktitle={ICLR},
  year={2025}
}

@inproceedings{lee2025removal,
  title={Removal Attack and Defense on AI-generated Content Latent-based Watermarking},
  author={Lee, De Zhang and Fang, Han and Wang, Hanyi and Chang, Ee-Chien},
  booktitle={ACM CCS},
  pages={2174--2188},
  year={2025}
}

@inproceedings{chen2025tag,
  title={TAG-WM: Tamper-Aware Generative Image Watermarking via Diffusion Inversion Sensitivity}, 
  author={Chen, Yuzhuo and Ma, Zehua and Fang, Han and Zhang, Weiming and Yu, Nenghai},
  booktitle={ICCV},
  pages= {16723-16732},
  year={2025},
  organization={IEEE}
}

@inproceedings{lee2025semantic,
  title={Semantic Watermarking Reinvented: Enhancing Robustness and Generation Quality with Fourier Integrity},
  author={Lee, Sung Ju and Cho, Nam Ik},
  booktitle={ICCV},
  pages={18759--18769},
  year={2025},
  organization={IEEE}
}

@inproceedings{li2025gaussmarker,
    title={GaussMarker: Robust Dual-Domain Watermark for Diffusion Models},
    author={Kecen Li and Zhicong Huang and Xinwen Hou and Cheng Hong},
    booktitle={ICML},
    year={2025},
}

@inproceedings{lishallow,
  title={Shallow Diffuse: Robust and Invisible Watermarking through Low-Dim Subspaces in Diffusion Models},
  author={Li, Wenda and Zhang, Huijie and Qu, Qing},
  booktitle={NeurIPS},
  year={2025}
}

@inproceedings{yang2025t2smark,
  author = {Yang, Jindong and Fang, Han and Zhang, Weiming and Yu, Nenghai and Chen, Kejiang},
  title = {T2SMark: Balancing Robustness and Diversity in Noise-as-Watermark for Diffusion Models},
  booktitle = {NeurIPS},
  pages = {118642--118668},
  volume = {38},
  year = {2025}
}

@inproceedings{hu2026spherical,
    title={Spherical Watermark: Encryption-Free, Lossless Watermarking for Diffusion Models},
    author={Xiaoxiao Hu and Jiaqi Jin and Sheng Li and Wanli Peng and Xinpeng Zhang and Zhenxing Qian},
    booktitle={ICLR},
    year={2026},
}

@inproceedings{arabi2025seal,
  title={Seal: Semantic aware image watermarking},
  author={Arabi, Kasra and Witter, R Teal and Hegde, Chinmay and Cohen, Niv},
  booktitle={ICCV},
  pages={16196--16205},
  year={2025},
  organization={IEEE}
}

@inproceedings{Zhu_2026_CVPR,
    author    = {Zhu, Yifan and Wang, Yihan and Gao, Xiao-Shan},
    title     = {Towards Robust Content Watermarking Against Removal and Forgery Attacks},
    booktitle = {CVPR Findings},
    year      = {2026},
    pages     = {8059-8069},
    organization={IEEE}
}

@inproceedings{zhang2026sembind,
  title={SemBind: Binding Diffusion Watermarks to Semantics Against Black-Box Forgery Attacks},
  author={Zhang, Xin and Yang, Zijin and Chen, Kejiang and Ma, Linfeng and Zhang, Weiming and Yu, Nenghai},
  booktitle={ICML},
  year={2026}
}

@inproceedings{Fernandez2023,
    author={Fernandez, Pierre and Couairon, Guillaume and J\'egou, Herv\'e and Douze, Matthijs and Furon, Teddy},
    title={The Stable Signature: Rooting Watermarks in Latent Diffusion Models},
    booktitle = {ICCV},
    year={2023},
    pages={22466-22477},
    organization={IEEE}
}

@inproceedings{fang2025syntag,
  title={SynTag: Enhancing the Geometric Robustness of Inversion-Based Generative Image Watermarking},
  author={Fang, Han and Chen, Kejiang and Ma, Zehua and Deng, Jiajun and Li, Yicong and Zhang, Weiming and Chang, Ee-Chien},
  booktitle={ICCV},
  pages={15416--15425},
  year={2025},
  organization={IEEE}
}

@article{yeh2026intrinsic,
  title={On the Intrinsic Limited Robustness of Latent-Based Watermarking},
  author={Yeh, Cheng-Han and Yu, Kuan-chun and Tsai, Cheng-Chang and Lu, Chun-Shien},
  journal={arXiv preprint arXiv:2610.08178},
  year={2026}
}

@inproceedings{
    sander2025watermark,
    title={Watermark Anything With Localized Messages},
    author={Tom Sander and Pierre Fernandez and Alain Oliviero Durmus and Teddy Furon and Matthijs Douze},
    booktitle={ICLR},
    year={2025},
}

@inproceedings{feng2024aqualora,
    title={AquaLo{RA}: Toward White-box Protection for Customized Stable Diffusion Models via Watermark Lo{RA}},
    author={Weitao Feng and Wenbo Zhou and Jiyan He and Jie Zhang and Tianyi Wei and others},
    booktitle={ICML},
    year={2024},
}

@inproceedings{fang2025cosda,
  title={Cosda: Enhancing the robustness of inversion-based generative image watermarking framework},
  author={Fang, Han and Chen, Kejiang and Yang, Zijin and Cui, Bosen and Zhang, Weiming and Chang, Ee-Chien},
  booktitle={AAAI},
  pages={2888--2896},
  year={2025}
}

@inproceedings{wang2025roar,
  title={ROAR: Reducing inversion error in generative image watermarking},
  author={Wang, Hanyi and Fang, Han and Wang, Shi-Lin and Chang, Ee-Chien},
  booktitle={ICCV},
  pages={19742--19751},
  year={2025},
  organization={IEEE}
}

@inproceedings{ho2020denoising,
  title={Denoising diffusion probabilistic models},
  author={Ho, Jonathan and Jain, Ajay and Abbeel, Pieter},
  booktitle={NeurIPS},
  volume={33},
  pages={6840--6851},
  year={2020}
}

@inproceedings{lu2022dpm,
  title={Dpm-solver: A fast ode solver for diffusion probabilistic model sampling in around 10 steps},
  author={Lu, Cheng and Zhou, Yuhao and Bao, Fan and Chen, Jianfei and Li, Chongxuan and Zhu, Jun},
  booktitle={NeurIPS},
  volume={35},
  pages={5775--5787},
  year={2022}
}

@inproceedings{song2020denoising,
  author       = {Jiaming Song and Chenlin Meng and Stefano Ermon},
  title        = {Denoising Diffusion Implicit Models},
  booktitle    = {ICLR},
  year         = {2021},
}

@inproceedings{mokady2023null,
  title={Null-text inversion for editing real images using guided diffusion models},
  author={Mokady, Ron and Hertz, Amir and Aberman, Kfir and Pritch, Yael and Cohen-Or, Daniel},
  booktitle={CVPR},
  pages={6038--6047},
  year={2023},
  organization={IEEE}
}

@inproceedings{rombach2022high,
  title={High-resolution image synthesis with latent diffusion models},
  author={Rombach, Robin and Blattmann, Andreas and Lorenz, Dominik and Esser, Patrick and Ommer, Bj{\"o}rn},
  booktitle={CVPR},
  pages={10684--10695},
  year={2022},
  organization={IEEE}
}

@misc{flux2024,
    author={Black Forest Labs},
    title={FLUX},
    year={2024},
    howpublished={\url{https://github.com/black-forest-labs/flux}},
}

@misc{flux-2-2025,
    author={Black Forest Labs},
    title={{FLUX.2: Frontier Visual Intelligence}},
    year={2025},
    howpublished={\url{https://bfl.ai/blog/flux-2}},
}

@inproceedings{esser2024scaling,
  title={Scaling rectified flow transformers for high-resolution image synthesis},
  author={Esser, Patrick and Kulal, Sumith and Blattmann, Andreas and Entezari, Rahim and M{\"u}ller, Jonas and Saini, Harry and Levi, Yam and others},
  booktitle={ICML},
  year={2024}
}

@misc{stabilityai2024sd35large,
  author       = {{Stability AI}},
  title        = {Stable Diffusion 3.5 Large},
  year         = {2024},
  howpublished = {Hugging Face Model Repository},
  url          = {https://huggingface.co/stabilityai/stable-diffusion-3.5-large}
}

@inproceedings{peebles2023scalable,
  title={Scalable diffusion models with transformers},
  author={Peebles, William and Xie, Saining},
  booktitle={ICCV},
  pages={4195--4205},
  year={2023},
  organization={IEEE}
}

@inproceedings{heusel2017gans,
  title={Gans trained by a two time-scale update rule converge to a local nash equilibrium},
  author={Heusel, Martin and Ramsauer, Hubert and Unterthiner, Thomas and Nessler, Bernhard and Hochreiter, Sepp},
  booktitle={NeurIPS},
  volume={30},
  pages = {6629–6640},
  year={2017}
}

@inproceedings{zhang2018unreasonable,
  author    = {Zhang, Richard and Isola, Phillip and Efros, Alexei A. and Shechtman, Eli and Wang, Oliver},
  title     = {The Unreasonable Effectiveness of Deep Features as a Perceptual Metric},
  booktitle = {CVPR},
  pages={586--595},
  year={2018},
  organization={IEEE}
}

@inproceedings{hessel2021clipscore,
  title={Clipscore: A reference-free evaluation metric for image captioning},
  author={Hessel, Jack and Holtzman, Ari and Forbes, Maxwell and Le Bras, Ronan and Choi, Yejin},
  booktitle={EMNLP},
  pages={7514--7528},
  year={2021}
}

@misc{santana2022stable,
  author       = {Gustavo Santana},
  title        = {Stable Diffusion Prompts},
  year         = {2022},
  howpublished = {Hugging Face Datasets},
  url          = {https://huggingface.co/datasets/Gustavosta/Stable-Diffusion-Prompts},
  note         = {Accessed: 2026-12-31}
}

@inproceedings{lin2014microsoft,
  title={Microsoft coco: Common objects in context},
  author={Lin, Tsung-Yi and Maire, Michael and Belongie, Serge and Hays, James and Perona, Pietro and Ramanan, Deva and Doll{\'a}r, Piotr and Zitnick, C Lawrence},
  booktitle={ECCV},
  pages={740--755},
  year={2014},
}

@inproceedings{zhao2024invisible,
  title={Invisible image watermarks are provably removable using generative ai},
  author={Zhao, Xuandong and Zhang, Kexun and Su, Zihao and Vasan, Saastha and Grishchenko, Ilya and Kruegel, Christopher and Vigna, Giovanni and Wang, Yu-Xiang and Li, Lei},
  booktitle={NeurIPS},
  volume={37},
  pages={8643--8672},
  year={2024}
}

@inproceedings{an2024waves,
  title = {{WAVES}: Benchmarking the Robustness of Image Watermarks},
  author = {An, Bang and Ding, Mucong and Rabbani, Tahseen and Agrawal, Aakriti and Xu, Yuancheng and Deng, Chenghao and Zhu, Sicheng and Mohamed, Abdirisak and others},
  booktitle = {ICML},
  pages = {1456--1492},
  year = 	 {2024},
}

@inproceedings{liu2025image,
  title={Image watermarks are removable using controllable regeneration from clean noise},
  author={Liu, Yepeng and Song, Yiren and Ci, Hai and Zhang, Yu and Wang, Haofan and others},
  booktitle={ICLR},
  volume={2025},
  pages={87310--87327},
  year={2025}
}

@inproceedings{meshram2026lowcompute,
    title={Low-Compute Watermark Removal via Dual-Domain Natural Projection},
    author={Pragati Shuddhodhan Meshram and Varun Chandrasekaran},
    booktitle={ICML},
    year={2026},
}

@inproceedings{shamshad2026raven,
  title={RAVEN: Erasing Invisible Watermarks via Novel View Synthesis},
  author={Shamshad, Fahad and Lukas, Nils and Nandakumar, Karthik},
  booktitle={CVPR},
  pages={82-91},
  year={2026},
  organization={IEEE}
}

@inproceedings{qiufuture,
  title={The Future Unmarked: Watermark Removal in AI-Generated Images via Next-Frame Prediction},
  author={Qiu, Huming and Wang, Zhaoxiang and Zhang, Mi and Zhang, Xiaohan and You, Xiaoyu and Yang, Min},
  booktitle={NeurIPS},
  year= {2025}
}

@inproceedings{muller2025black,
  title={Black-box forgery attacks on semantic watermarks for diffusion models},
  author={M{\"u}ller, Andreas and Lukovnikov, Denis and Thietke, Jonas and Fischer, Asja and Quiring, Erwin},
  booktitle={CVPR},
  pages={20937--20946},
  year={2025},
  organization={IEEE}
}

@inproceedings{kassis2025unmarker,
  title={Unmarker: A universal attack on defensive image watermarking},
  author={Kassis, Andre and Hengartner, Urs},
  booktitle={IEEE S\&P},
  pages={2602--2620},
  year={2025},
}

@inproceedings{cao2026marknull,
  title={$\{$MarkNull$\}$:$\{$Model-Agnostic$\}$ Watermark Removal in $\{$AI-Generated$\}$ Images via $\{$On-Manifold$\}$ Latent Manipulation},
  author={Cao, Jie and Li, Qi and Zhang, Zelin and Wu, Xiaodong and Liu, Lingshuang and Li, Xiangman and Ni, Jianbing},
  booktitle={USENIX Security},
  pages={4721--4740},
  year={2026}
}

@inproceedings{Jiang2026WRATHTW,
  title={WRATH: Turning Watermark Robustness Against Itself via a Watermark-Agnostic Black-Box Invalidation Attack},
  author={Nan Jiang and Juan Hu and Bangjie Sun and Terence Sim and Jun Han},
  booktitle={IEEE S\&P},
  year={2026},
  pages={379-397},
}

@article{popescu2005exposing,
  title={Exposing digital forgeries by detecting traces of resampling},
  author={Popescu, Alin C and Farid, Hany},
  journal={IEEE TSP},
  volume={53},
  number={2},
  pages={758--767},
  year={2005},
  publisher={IEEE}
}

@inproceedings{lin2025crack,
  title={A Crack in the Bark: Leveraging Public Knowledge to Remove $\{$Tree-Ring$\}$ Watermarks},
  author={Lin, Junhua and Juarez, Marc},
  booktitle={USENIX Security},
  pages={7331--7348},
  year={2025}
}

@inproceedings{lee2026proof,
  title={Proof-of-Authorship for Diffusion-based AI Generated Content},
  author={Lee, De Zhang and Fang, Han and Chang, Ee-Chien},
  booktitle={ACM CCS},
  year={2026}
}

@inproceedings{liu2026robust,
  title={Robust Watermarks Meet Backdoored Models: Evading Diffusion Semantic Watermarks via Stealthy Backdoor},
  author={Liu, Jinyuan and Cong, Tianshuo and Li, Pei and Wang, Tianrui and He, Xinlei and Wang, Anyu and Wang, Xiaoyun},
  booktitle={USENIX Security},
  pages={281--300},
  year={2026}
}

@article{goonatilake2026removing,
  title={Removing the Watermark Is Not Enough: Forensic Stealth in Generative-AI Watermark Removal},
  author={Goonatilake, Yevin Nikhel and Ateniese, Giuseppe},
  journal={arXiv preprint arXiv:2605.09203},
  year={2026}
}

@article{jain2025forging,
  title={Forging and removing latent-noise diffusion watermarks using a single image},
  author={Jain, Anubhav and Kobayashi, Yuya and Murata, Naoki and Takida, Yuhta and others},
  journal={arXiv preprint arXiv:2504.20111},
  year={2025}
}

@article{zhu2025optimization,
  title={Optimization-Free Universal Watermark Forgery with Regenerative Diffusion Models},
  author={Zhu, Chaoyi and Li, Zaitang and Yang, Renyi and Birke, Robert and Chen, Pin-Yu and Ho, Tsung-Yi and Chen, Lydia Y.},
  journal={arXiv preprint arXiv:2506.06018},
  year={2025}
}

@inproceedings{yang2024can,
  title={Can Simple Averaging Defeat Modern Watermarks?},
  author={Pei Yang and Hai Ci and Yiren Song and Mike Zheng Shou},
  booktitle={NeurIPS},
  volume = {37},
  pages = {56644--56673},
  year={2024}
}

@inproceedings{dong2025wmcopier,
    title={{WMC}opier: Forging Invisible Watermarks on Arbitrary Images},
    author={Ziping Dong and Chao Shuai and Zhongjie Ba and Peng Cheng and Zhan Qin and Qinglong Wang and Kui Ren},
    booktitle={NeurIPS},
    volume = {38},
    pages = {138035--138065},
    year={2025},
}

@inproceedings{souvcek2025transferable,
    title = {Transferable Black-Box One-Shot Forging of Watermarks via Image Preference Models},
    author = {Sou\v{c}ek, Tom\'{a}\v{s} and Rebuffi, Sylvestre-Alvise and Fernandez, Pierre and Jovanovi\'{c}, Nikola and others},
    booktitle = {NeurIPS},
    pages = {50251--50274},
    volume = {38},
    year = {2025}
}

@inproceedings{lee2026rethinking,
    title={Rethinking Forgery Attacks on Semantic Watermarks in Black-Box Settings: A Geometric Distortion Perspective},
    author={Cheng-Yi Lee and Yichi Zhang and Yuchen Yang and Chun-Shien Lu and Jun-Cheng Chen},
    booktitle={ICML},
    year={2026},
}

@inproceedings{ballé2018variational,
    title={Variational image compression with a scale hyperprior},
    author={Johannes Ballé and David Minnen and Saurabh Singh and Sung Jin Hwang and Nick Johnston},
    booktitle={ICLR},
    year={2018},
}

@inproceedings{yang2020improving,
 author = {Yang, Yibo and Bamler, Robert and Mandt, Stephan},
 title = {Improving Inference for Neural Image Compression},
  booktitle = {NeurIPS},
 volume = {33},
 pages = {573--584},
 year = {2020}
}

@inproceedings{cheng2020learned,
  title={Learned image compression with discretized gaussian mixture likelihoods and attention modules},
  author={Cheng, Zhengxue and Sun, Heming and Takeuchi, Masaru and Katto, Jiro},
  booktitle={CVPR},
  pages={7936--7945},
  year={2020},
  organization={IEEE}
}

@inproceedings{esser2021taming,
  title={Taming transformers for high-resolution image synthesis},
  author={Esser, Patrick and Rombach, Robin and Ommer, Bjorn},
  booktitle={CVPR},
  pages={12873--12883},
  year={2021},
  organization={IEEE}
}

@article{radford2021learning,
  title={Learning transferable visual models from natural language supervision},
  author={Radford, A},
  journal={arXiv preprint arXiv:2103.00020},
  year={2021}
}

@article{oquab2024dinov2,
    title={{DINO}v2: Learning Robust Visual Features without Supervision},
    author={Maxime Oquab and Timoth{\'e}e Darcet and Th{\'e}o Moutakanni and Huy V. Vo and Marc Szafraniec and Vasil Khalidov and Pierre Fernandez and others},
    journal={TMLR},
    issn={2835-8856},
    year={2024},
}

@article{simeoni2025dinov3,
    title={{DINO}v3},
    author={Oriane Sim{\'e}oni and Huy V. Vo and Maximilian Seitzer and Federico Baldassarre and Maxime Oquab and Cijo Jose and Vasil Khalidov and et al.},
    journal={TMLR},
    issn={2835-8856},
    year={2026},
}

@inproceedings{pizzi2022self,
  title={A self-supervised descriptor for image copy detection},
  author={Pizzi, Ed and Roy, Sreya Dutta and Ravindra, Sugosh Nagavara and Goyal, Priya and Douze, Matthijs},
  booktitle={CVPR},
  pages={14512--14522},
  year={2022},
  organization={IEEE}
}

\end{document}